%% file: article.tex
\documentclass[12pt]{spieman}  
\usepackage{amsmath,amsfonts,amssymb}
\usepackage{graphicx}
\usepackage{mathrsfs}
\usepackage{setspace}
\usepackage{lscape}
\usepackage{tocloft}
\usepackage{lineno}
\usepackage{multirow}
\usepackage{threeparttable}
\usepackage{tikz}
\usepackage[table]{xcolor}

\newcommand{\pks}{PKS2155--304}
\newcommand{\gtwo}{G21.5--0.9}
\newcommand{\authorname}[1]{\mbox{#1}}

\definecolor{lime}{HTML}{A6CE39}
\DeclareRobustCommand{\orcidicon}{
	\begin{tikzpicture}
	\draw[lime, fill=lime] (0,0) 
	circle [radius=0.13] 
	node[white] {{\fontfamily{qag}\selectfont \fontsize{5pt}{0pt}\selectfont ID}};
	\draw[white, fill=white] (-0.065,0.095) 
	circle [radius=0.005];
	\end{tikzpicture}
	\hspace{-2mm}
}
\foreach \x in {A, ..., Z}{\expandafter\xdef\csname orcid\x\endcsname{\noexpand\href{https://orcid.org/\csname orcidauthor\x\endcsname}
			{\noexpand\orcidicon}}
}

\title{Cross-Calibration of the Effective Area of XRISM Instruments with NuSTAR, NICER, Swift, XMM--Newton, and Chandra Observatories using \pks\ and \gtwo}
\author[a*\orcidA]{\authorname{Shun Inoue}}
\author[b,c,d\orcidB]{\authorname{Ay\c{s}eg\"{u}l T\"{u}mer}}
\author[e\orcidC]{\authorname{Eric D. Miller}}
\author[f\orcidD]{\authorname{Hiroyuki Uchida}}
\author[a\orcidE]{\authorname{Takayuki Hayashi}}
\author[b,c,d]{\authorname{Tahir Yaqoob}}
\author[g\orcidT]{\authorname{Laura Brenneman}}
\author[h\orcidF]{\authorname{Kumiko Nobukawa}}
\author[i\orcidG]{\authorname{Koji Mori}}
\author[j\orcidH]{\authorname{Takaaki Tanaka}}
\author[c\orcidI]{\authorname{Takashi Okajima}}
\author[f\orcidQ]{\authorname{Yoshiaki Kanemaru}}
\author[k,l\orcidJ]{\authorname{Takayoshi Kohmura}}
\author[k]{\authorname{Mayu Higuchi}}
\author[k]{\authorname{Shunta Nakatake}}
\author[k\orcidR]{\authorname{Seoru Ito}}
\author[i\orcidK]{\authorname{Hiromasa Suzuki}}
\author[m\orcidL]{\authorname{Hideki Uchiyama}}
\author[n\orcidM]{\authorname{Hiroshi Murakami}}
\author[o\orcidN]{\authorname{Hiroshi Nakajima}}
\author[p\orcidO]{\authorname{Masayoshi Nobukawa}}
\author[q\orcidP]{\authorname{Shogo Kobayashi}}
\author[b,c,d\orcidU]{\authorname{Rozenn Boissay-Malaquin}}
\author[r]{\authorname{Yuya Kanasugi}}
\author[r\orcidX]{\authorname{Yugo Motogami}}
\author[r,f\orcidV]{\authorname{Yukikatsu Terada}}
\author[c\orcidW]{\authorname{Caroline A. Kilbourne}}
\author[s\orcidY]{\authorname{Megan E. Eckart}}

\affil[a]{Department of Physics, Kyoto University, Kitashirakawa-Oiwake-cho, Sakyo-ku, Kyoto 606-8502, Japan}
\affil[b]{Center for Space Science and Technology, University of Maryland, Baltimore County (UMBC), Baltimore, MD 21250, USA}
\affil[c]{NASA/Goddard Space Flight Center, Greenbelt, MD 20771, USA}
\affil[d]{Center for Research and Exploration in Space Science and Technology, NASA/GSFC (CRESST II), Greenbelt, MD 20771, USA}
\affil[e]{Kavli Institute for Astrophysics and Space Research, Massachusetts Institute of Technology, 70 Vassar St, Cambridge, MA 02139, USA} 
\affil[f]{Institute of Space and Astronautical Science (ISAS), Japan Aerospace Exploration Agency (JAXA), Kanagawa 252-5210, Japan}
\affil[g]{Center for Astrophysics, Harvard \& Smithsonian, Cambridge, MA, USA}
\affil[h]{Department of Physics, Kindai University, 3-4-1 Kowakae, Higashi-Osaka, Osaka 577-8502, Japan}
\affil[i]{Faculty of Engineering, University of Miyazaki, 1-1
Gakuen-Kibanadai-Nishi, Miyazaki, Miyazaki 889-2192, Japan}
\affil[j]{Department of Physics, Konan University, 8-9-1 Okamoto, Higashinada, Kobe, Hyogo 658-8501, Japan}
\affil[k]{Department of Physics, Tokyo University of Science, 2641 Yamazaki, Noda, Chiba 278-8510, Japan}
\affil[l]{Research Center for Space System Innovation, Research Institute for Science \& Technology, Tokyo University of Science, 2641 Yamazaki, Noda, Chiba 278-8510, Japan}
\affil[m]{Faculty of Education, Shizuoka University, Shizuoka 422-8529, Japan}
\affil[n]{Department of Data Science, Tohoku Gakuin University, Miyagi 984-8588, Japan}
\affil[o]{College of Science and Engineering, Kanto Gakuin University, Kanagawa 236-8501, Japan}
\affil[p]{Department of Teacher Training and School Education, Nara University of Education, Nara 630-8528, Japan}
\affil[q]{Department of Physics, Rikkyo University, 3-34-1 Nishi Ikebukuro, Toshima-ku, Tokyo 171-8501, Japan}
\affil[r]{Department of Physics, Saitama University, Saitama 338-8570, Japan}
\affil[s]{Lawrence Livermore National Laboratory, Livermore, CA 94550, USA}

\cftpagenumbersoff{figure}
\cftpagenumbersoff{table} 
\begin{document} 
\maketitle

\begin{abstract}
We report a cross-calibration study of the effective area of instruments onboard XRISM with currently active X-ray observatories, including NuSTAR, NICER, Swift, XMM--Newton, and Chandra, as well as an intrinsic calibration study between Xtend and Resolve instruments onboard XRISM.
This study uses the BL Lacertae object \pks\ as a point source and the pulsar wind nebula \gtwo\ as an extended source.
The XRISM observations used in this study were obtained in 2023 December for \pks\ and in 2024 March for \gtwo, with the Resolve gate valve closed configuration.
The intrinsic flux agreement between Xtend and Resolve is within 4\% in the 2.3$-$8.0 keV band for \pks\ and within 7\% in the 2.3$-$12.0 keV band for \gtwo.
Larger discrepancies are found below 2.3 keV, reaching 13\% for \pks\ and 18\% for \gtwo.
For \pks, the XRISM results are consistent with NICER and NuSTAR within statistical errors in the 1$-$5 keV and 3$-$7 keV bands, while the flux discrepancy with Swift reaches up to 31\% in 1$-$5 keV.
For \gtwo, none of the instrument pairs are consistent within their statistical uncertainties, except for Xtend and Swift and for Resolve and Chandra in the 3$-$7~keV band.
The flux differences between XRISM and NuSTAR, Swift, Chandra, and XMM--Newton reach up to 12\%, 8\%, 6\%, and 19\%, respectively.
These discrepancies are comparable to the typical cross-calibration offsets among X-ray satellites reported in previous studies.
\end{abstract}


{\noindent \footnotesize\textbf{*}Shun Inoue,  \linkable{inoue@cr.scphys.kyoto-u.ac.jp } }

\begin{spacing}{1}   

\section{Introduction}
\label{sect:intro}  
The X-Ray Imaging and Spectroscopy Mission (XRISM)\cite{Tashiro_2025} is an X-ray satellite launched in 2023 September that carries the X-ray CCD camera Xtend\cite{Noda_2025, Uchida_2025} and the microcalorimeter Resolve\cite{Kelley_2025, Ishisaki_2025}.
Xtend performs wide field imaging observations over 0.4$-$13 keV with an energy resolution of 170$-$180 eV at 6 keV and a field of view of $38.5 \times 38.5$ arcmin$^{2}$\cite{Uchida_2025}.
Resolve performs high-energy resolution spectroscopy over 1.7$-$12 keV with an energy resolution of 4.5 eV at 6 keV\cite{Porter_2025} and a field of view of $2.9 \times 2.9$ arcmin$^{2}$\cite{Hayashi_2024}, with the gate valve\cite{Midooka_2021} closed.
Since launch, the in-orbit performance evaluation and calibration of both instruments have been actively pursued\cite{Uchida_2025, Suzuki_2025, Mochizuki_2025, Maeda_2025, Mizumoto_2025, Porter_2025, Eckart_2025, Sawada_2025}, based on the XRISM in-flight calibration plan\cite{Miller_2020}.

The purpose of this paper is to present the cross-calibration status of XRISM based on in-orbit data, with particular emphasis on the effective area and the accuracy of flux agreement.
For Xtend, the effective area is determined by that of the X-ray Mirror Assembly (XMA),
the transmission of the XMA thermal shield (TS), the transmission of the Contamination Blocking Filter (CBF), and the quantum efficiency of the Soft X ray Imager (SXI) CCD chips\cite{Uchida_2020, Noda_2025}.
For Resolve, the effective area is determined by that of the XMA, the XMA-TS transmission,
the transmission of the thin optical blocking filters in the Dewar, the transmission of the gate valve and the detector quantum efficiency\cite{Midooka_2021, Ishisaki_2025}.
For both Xtend and Resolve, the Ancillary Response File (ARF) file is calculated for each observation by the analysis software using the calibration database (CalDB) and information specific to the observation, following the methodology described in Yaqoob et al.\cite{Yaqoob_2018}

There are two aspects of the in-orbit cross-calibration of the effective area for XRISM.
One is the intrinsic calibration between the two instruments onboard XRISM, Xtend and Resolve.
The other is the cross-calibration between XRISM and other X-ray satellites.
These calibration accuracies have begun to be discussed in both science and instrument papers of XRISM.
Mizumoto et al.\cite{Mizumoto_2026} conducted simultaneous spectral fitting of the Z-source Cygnus X-2 in 3$-$10 keV and reported that the cross-normalization of Resolve to Xtend is 1.074.
Brenneman et al.\cite{Brenneman_2025} found an Xtend to XMM--Newton PN flux offset of $\sim 20\%$ below 3 keV in the spectrum of the Seyfert 1 galaxy MCG$-$6$-$30$-$15, even after introducing a cross-normalization constant.
The study most directly relevant to this work is that of the XRISM Collaboration et al.,\cite{xrism_2025} which performed a cross-calibration using simultaneous observations of NGC~3783 with XRISM, XMM--Newton\cite{Jansen_2001}, Chandra\cite{Weisskopf_2000, Weisskopf_2002}, and Nuclear Spectroscopic Telescope Array (NuSTAR)\cite{Harrison_2013}.
They investigated the energy dependence of the flux agreement between Xtend and Resolve and between XRISM and the other satellites, and summarized the results with empirical functions.

Cross-normalization factors derived from simultaneous spectral fits do not generally provide unique measures of cross-calibration.
The inferred values can depend on the adopted spectral model and energy band.
For time variable sources, they can also depend on the exact matching of the good time intervals among the instruments.
These limitations must therefore be considered when interpreting comparisons of fitted fluxes among different instruments.

In this study, we use \pks\ and \gtwo, which have simple spectral shapes and are well suited for calibrating the effective area below 10 keV.\cite{Guainazzi_2015}
Coordinated observations of \pks\ with XRISM, NuSTAR, Neutron Star Interior Composition Explorer (NICER)\cite{Gendreau_2016}, and The Neil Gehrels Swift Observatory (Swift)\cite{Gehrels_2004} were conducted for calibration purposes from 2023 December 7 to 8.
For \pks, we compare the spectra using the time intervals overlapping with the observations of each satellite.
The XRISM observations of \gtwo, whose X-ray flux is stable over human time scales, were conducted in 2024 March without simultaneous observations by the other observatories.
We compare the XRISM spectra of \gtwo\ with archival data from XMM--Newton, Chandra, Swift, and NuSTAR.

\begin{figure}[t]
\begin{center}
\includegraphics[width=0.9\textwidth]{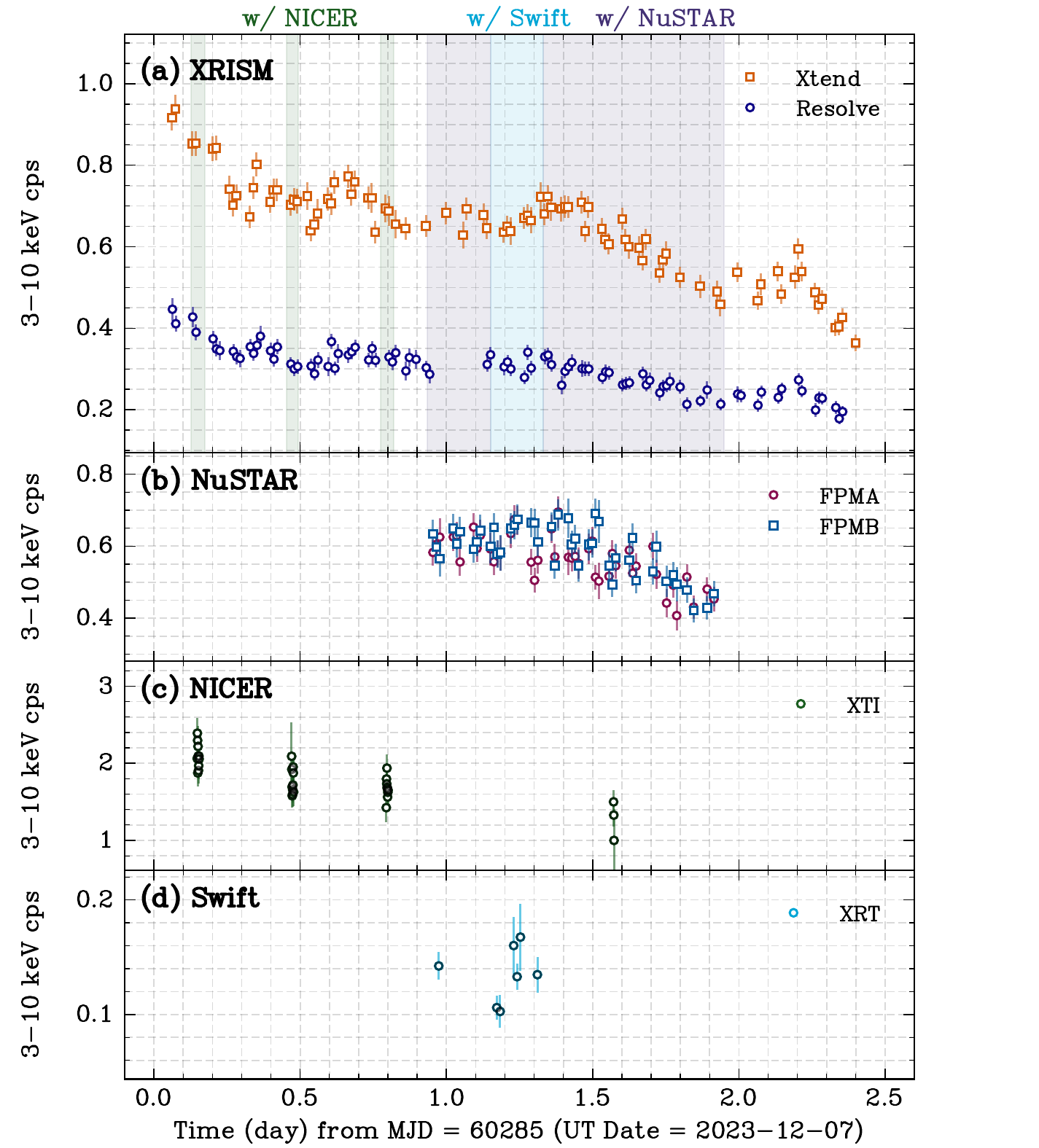}
\caption{
Light curves (3--10 keV) of \pks\ obtained by the coordinated observations in 2023 December.
Panels (a), (b), (c), and (d) show the XRISM, NuSTAR, NICER, and Swift light curves, respectively.
The time bin size is 1000 s for panels (a), (b), and (d), and 64 s for panel (c).
The green, blue, and purple shaded regions in panel (a) indicate the XRISM spectrum extraction intervals used for comparison with the NICER, Swift, and NuSTAR spectra, respectively.
The error bars represent $1\sigma$ statistical uncertainties.
}
\label{fig:PKS2155304_curves}
 \end{center}
\end{figure}

The structure of this paper is as follows.
Section~\ref{sec:targets_observations} describes the two targets and the observations.
Section~\ref{sec:reduction_extraction} presents the data reduction and spectral extraction procedures.
Section~\ref{sec:fitting_procedure} describes the spectral analysis procedures.
Section~\ref{sec:calibration_results} compares the spectral parameters and presents the cross-calibration results.
Section~\ref{sec:summary} summarizes our conclusions.
All error ranges indicate the 90\% confidence level unless otherwise stated.

\section{Targets and Observations}\label{sec:targets_observations}
\subsection{\pks}
\pks\ is a BL Lacertae object at a redshift of $z = 0.116$ \cite{Falomo_1993}.
It has been widely used as a cross-calibration target for X-ray satellites because of its simple spectral shape and well-suited brightness\cite{Ishida_2011, Madsen_2017}.
In the energy bands relevant for the present study, its X-ray spectrum can be approximated by a single power-law model.
Its X-ray flux of $\sim 10^{-11}$ erg cm$^{-2}$ s$^{-1}$ is high enough to provide sufficient photon statistics, but not so high as to cause significant pile-up in most missions.
One caveat is that \pks\ exhibits variability on timescales of several hours.
Therefore, simultaneous observations are essential for cross-calibration with this target.

\input{PKS2155304/observation_log}
\input{PKS2155304/gti}

\pks\ was observed with XRISM, NuSTAR, NICER, and Swift from 2023 December 7 to 8 (Figure~\ref{fig:PKS2155304_curves}).
The participating instruments were Xtend and Resolve onboard XRISM, the Focal Plane Modules (FPMA and FPMB) onboard NuSTAR, the X-ray Timing Instrument (XTI) onboard NICER, and the X-Ray Telescope (XRT)\cite{Burrows_2005} onboard Swift.
The observation logs are summarized in Table~\ref{tab:pks_obs_log}.
The count rates of both Resolve and Xtend slightly decreased throughout the XRISM observation.
The XRISM observation has the longest exposure and the NuSTAR, NICER, and Swift observations each overlap with part of the XRISM observation.
However, there is no time interval during which all four satellites observed \pks\ simultaneously.
Therefore, we extracted XRISM spectra using the time intervals that overlap with the observations of each satellite.
We then performed the spectral comparison separately for each satellite.
The time intervals used to extract the XRISM spectra of \pks\ for comparison with each satellite are shown in Figure~\ref{fig:PKS2155304_curves}(a) and summarized in Table~\ref{tab:pks_common_GTI}.

\subsection{\gtwo}

\begin{figure}[t]
\begin{center}
\includegraphics[width=0.9\textwidth]{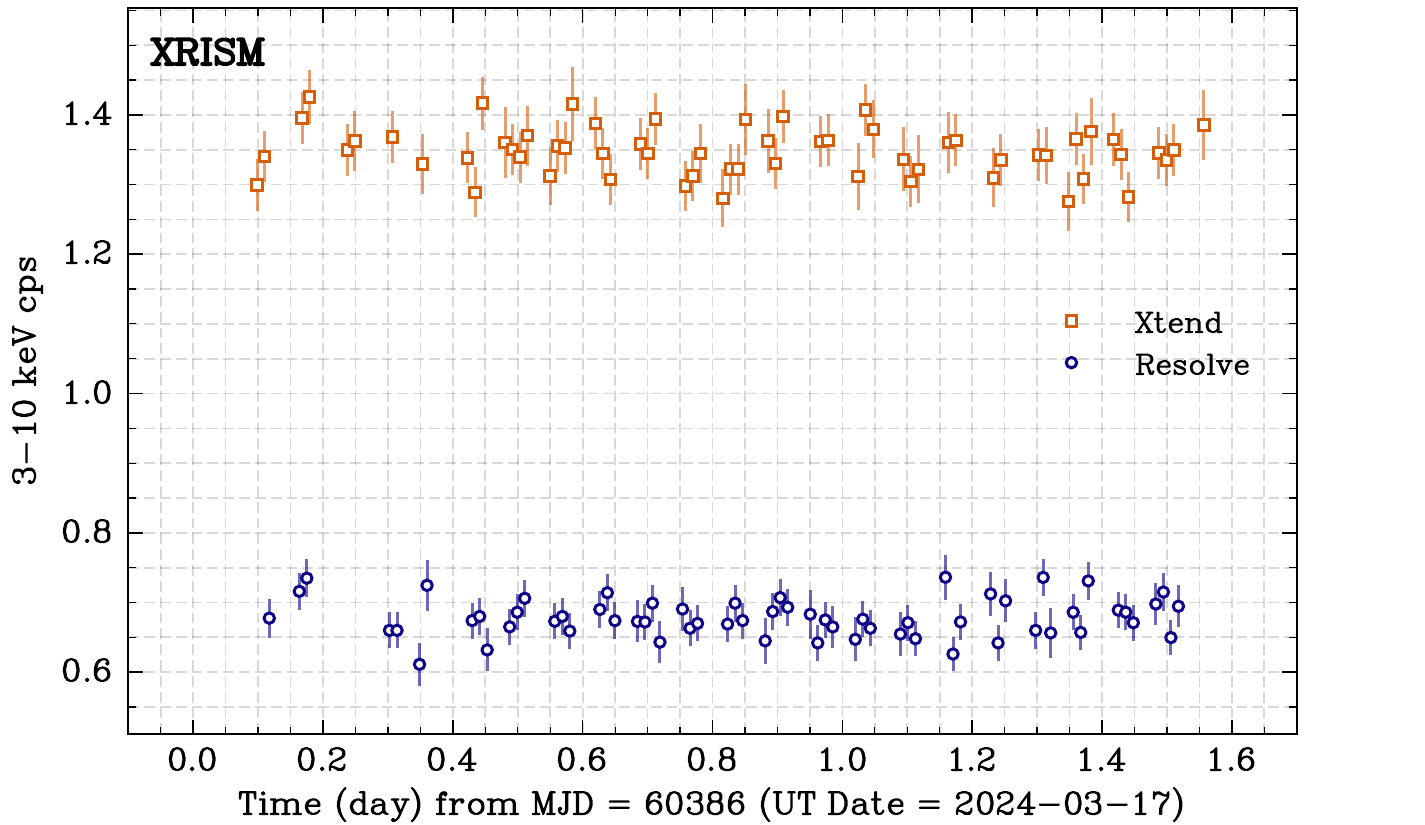}
\caption{
Light curves (3--10 keV) of \gtwo. The time bin size is 1000 s. The error bars represent $1\sigma$ statistical uncertainties.
}
\label{fig:G215_09_curves}
 \end{center}
\end{figure}

\input{G215_09/observation_log}

\gtwo\ is a pulsar wind nebula located at 4.7 kpc from the  Sun\cite{Camilo_2006}.
Its X-ray spectrum is represented by a power-law \cite{Safi-Harb_2001, Bocchino_2005, Tsujimoto_2011} or broken power-law with a break energy at 7$-$9 keV \cite{Nynka_2014, Hitomi_2018}.
Since this source has similar advantages to \pks\ as a calibration target, it has also long been used for the calibration of X-ray satellites \cite{Slane_2000, Tsujimoto_2011}.
The differences from \pks\ as a calibration target are as follows.
First, \gtwo\ does not show time variability over human time scales\cite{Tsujimoto_2011}, and simultaneous observations are therefore not required for cross-calibration.
Second, \gtwo\ is a spatially extended source, with an angular size of approximately 3 arcmin, consisting of the central pulsar PSR J1833$-$1034 and the pulsar wind nebula powered by the pulsar.
Third, soft X-rays below 1 keV are strongly absorbed because of the large interstellar extinction ($> 10^{22}$ cm$^{-2}$).

\gtwo\ was observed with XRISM for 58 ks from 2024 March 17 to 18.
No simultaneous observations were conducted by other X ray observatories.
The count rates of both Resolve and Xtend were stable throughout the XRISM observation (Figure \ref{fig:G215_09_curves}).
For the cross-calibration, we analyzed archival data of \gtwo\ from Swift, NuSTAR, XMM--Newton, and Chandra.
The participating instruments were Xtend and Resolve onboard XRISM, FPMA and FPMB onboard NuSTAR, XRT onboard Swift, European Photon Imaging Camera (EPIC) MOS\cite{Turner_2001} and PN\cite{Struder_2001} cameras onboard XMM--Newton, and Advanced CCD imaging spectrometer (ACIS)\cite{Garmire_2003} onboard Chandra.
Since \gtwo\ is an extended source, NICER was not included in this analysis because it is a non imaging detector.
We selected archival data with relatively long exposures for each satellite to reduce the statistical uncertainty in the cross-calibration.
The observation logs of XRISM and the archival data used in this study are summarized in Table~\ref{tab:gtwo_obs_log}.

\begin{figure}[]
\begin{center}
\includegraphics[width=0.8\textwidth]{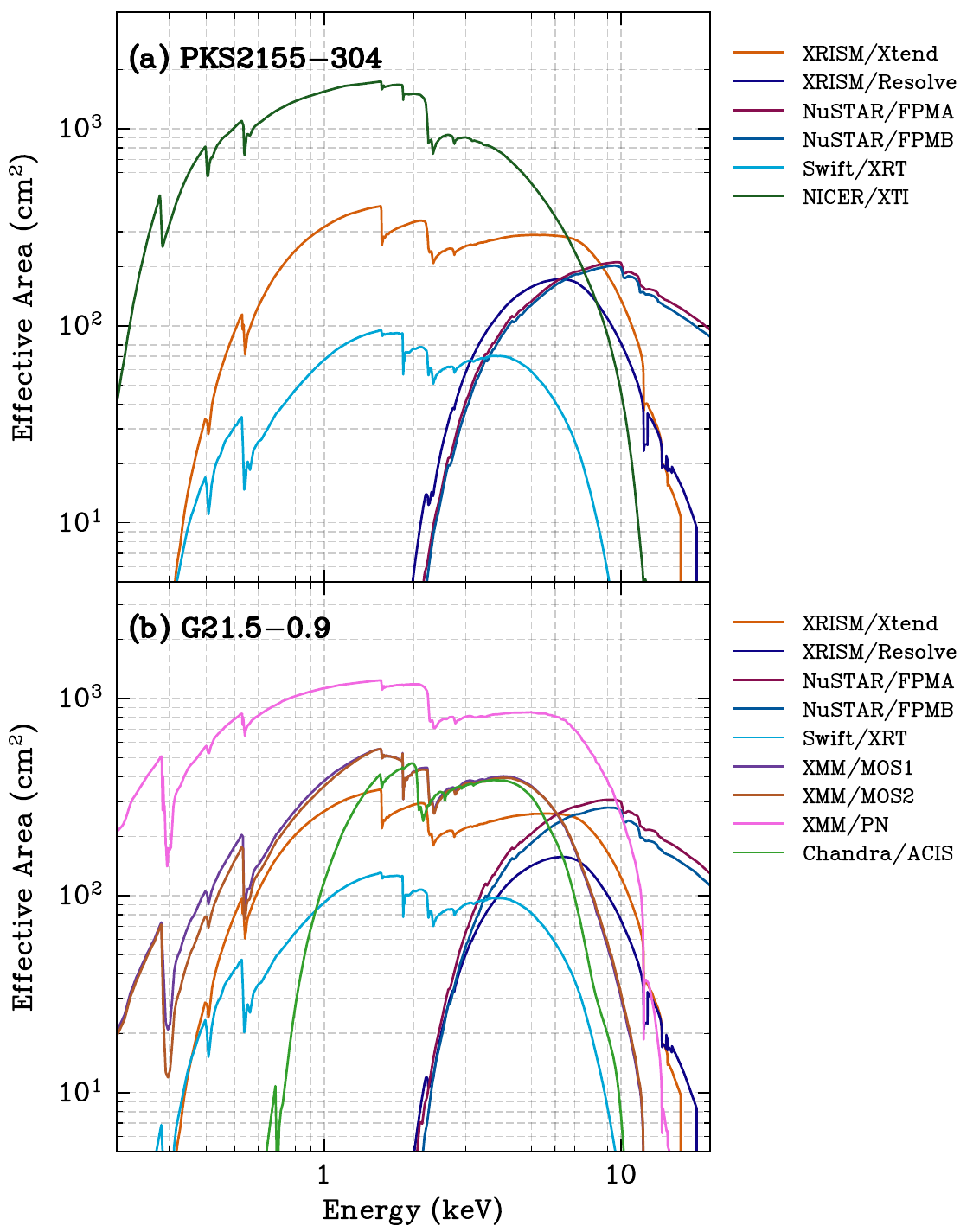}
\caption{
Effective area curves of the instruments used to analyze (a) \pks\ and (b) \gtwo.
The curves were obtained with the \texttt{plot efficiency} command in Xspec using the RMF and ARF files adopted in the spectral fits.
The Resolve curves therefore include the Hp event fraction encoded in the RMF and represent the net effective areas used in the fits.
For \gtwo, the Xtend and Resolve ARFs were generated using input images covering a circular region with a radius of 200~arcsec and were therefore normalized to the emission within this region.
The curves shown here correspond to these ARFs before applying the flux correction for the 100~arcsec spectral extraction region.
}
\label{fig:effective_area}
 \end{center}
\end{figure}

\section{Data Reduction and Extraction}\label{sec:reduction_extraction}
\begin{figure}[t]
\begin{center}
\includegraphics[width=0.8\textwidth]{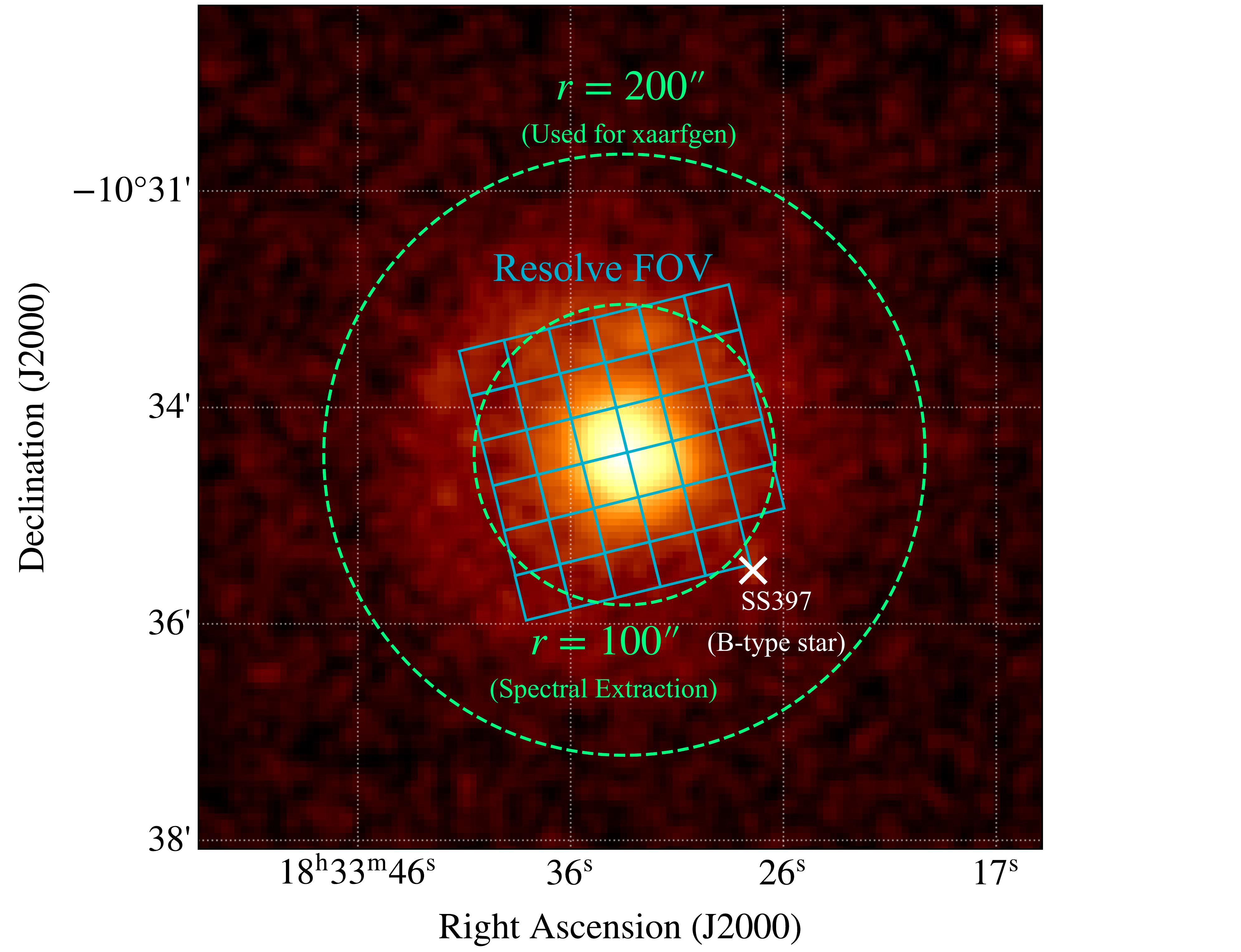}
\caption{
XMM-Newton MOS1 image of \gtwo.
The Resolve field of view is indicated by blue squares outlining the individual pixels.
The green dashed circles with radii of 100 and 200~arcsec indicate the spectral extraction region and the region used to generate the input image for \texttt{xaarfgen}, respectively.
The position of SS~397, a nearby B-type star, is marked with a white cross.
}
\label{fig:G215_09_xmm_image}
 \end{center}
\end{figure}

We analyzed the data of XRISM (Xtend and Resolve), NuSTAR (FPMA and FPMB), Swift (XRT), and NICER (XTI) for \pks\ and XRISM (Xtend and Resolve), NuSTAR (FPMA and FPMB), Swift (XRT), Chandra (ACIS), and XMM--Newton (MOS1, MOS2, and PN) for \gtwo.
Figure~\ref{fig:effective_area} shows the net effective areas of the participating instruments obtained with the \texttt{plot efficiency} command in Xspec using the Response Matrix File (RMF) and ARF files adopted in the spectral fits.
We generally followed the analysis methods of previous cross-calibration studies when data from the same satellites were used, referring to Madsen et al.\cite{Madsen_2017} for \pks\ and Tsujimoto et al.\cite{Tsujimoto_2011} for \gtwo.
For \gtwo, we adopted a common circular flux aperture with a radius of 100~arcsec to approximately match the field of view of Resolve (Figure \ref{fig:G215_09_xmm_image}), rather than the 165~arcsec radius used by Tsujimoto et al.\ \cite{Tsujimoto_2011}.
The nearby B-type star SS~397 lies just outside this 100~arcsec aperture.
Point spread functions and radii of spectral extraction regions are summarized in Table \ref{tab:PKS2155_304_psf} and \ref{tab:G215_09_psf}.

\input{PKS2155304/psf}
\input{G215_09/psf}

\subsection{XRISM}
We downloaded the Rev. 3 XRISM data from ISAS/JAXA's DARTS.
The Observation Identification Numbers (ObsIDs) are 000127000 and 100001010 for \pks\ and \gtwo, respectively.
All data were reprocessed with the \texttt{xapipeline} command with the standard screening criteria using HEASoft 6.36 and the 20260315 version of CalDB.

\subsubsection{Xtend}
The Xtend observations of \pks\ and \gtwo\ were conducted in the 1/8 and full window modes\cite{Uchida_2025}, respectively.
For \pks, the shorter frame exposure of the 1/8 window mode, approximately 0.5~s compared with 4~s in the full window mode, reduces the risk of photon pile-up from the bright point source \cite{Noda_2025,Uchida_2025, Yoneyama_2025}.
For \gtwo, the full window mode provides wider spatial coverage of the extended emission and surrounding background.

We extracted the light curves and spectral files with \texttt{xselect} after the reprocessing described above.
For \pks, the source spectrum was extracted from a circular region with a radius of 2 arcmin, excluding the area outside the field of view. We adopted a circular source region because \pks\ is a point source and this geometry provides a symmetric extraction region around the source position inside the field of view.
The background spectrum was extracted from a nearby rectangular region with a size of $383 \times 132$ arcsec$^{2}$, whose center was located at an angular separation of 680 arcsec from the source center.
For \gtwo, the source spectrum was extracted from a circular region with a radius of 100 arcsec.
Although the emission from \gtwo\ extends beyond 100 arcsec\cite{Tsujimoto_2011}, we set the extraction radius to 100 arcsec to approximately match the field of view of Resolve, $2.9 \times 2.9$ arcmin$^{2}$.\cite{Hayashi_2024}
The Xtend count rate of \gtwo\ in all energy bands within the 100~arcsec extraction radius is $\sim 3$~counts~s$^{-1}$, corresponding to an average surface brightness of $\sim 0.3$~counts~s$^{-1}$~arcmin$^{-2}$.
This is about a factor of nine below the surface brightness corresponding to a 10\% pile-up limit in the full-window simulations of Yoneyama et al.\cite{Yoneyama_2025}.
The background spectrum was extracted from a circular region with a radius of 200 arcsec, whose center was located at an angular separation of 630 arcsec from the source center.
For both \pks\ and \gtwo, the area-scaled background counts were less than 1\% of the source counts, as shown in Table \ref{tab:PKS2155304_background_ratio} and \ref{tab:G215_09_background_ratio}.

The RMF files, exposure maps, and ARF files were generated with the \texttt{xtdrmf}, \texttt{xaexpmap}, and \texttt{xaarfgen} commands, respectively.
Following the XRISM analysis advisory in the Quick-Start Guide v3.2, we reset the \texttt{OPTAOFFX} and \texttt{OPTAOFFY} keywords in the exposure map files to zero before running \texttt{xaarfgen}.
For \pks, we generated ARF files for a point source.
For \gtwo, we generated ARF files for an extended source using the \texttt{image} option.
As the input source image, we used an XMM--Newton image (Section \ref{subusubsec:XMM}) covering a circular region with a radius of 200~arcsec to account for photons originating outside the spectral extraction region that were scattered into it by the telescope point spread function (Figure \ref{fig:G215_09_xmm_image}).
Since the resulting ARF was normalized to the total emission within this 200~arcsec radius, we multiplied the fitted flux by a correction factor defined as the ratio of the XMM--Newton image counts within 100~arcsec to those within 200~arcsec.
The correction factors were 0.873$\pm0.002$ in the 1.8$-$12~keV band, 0.858$\pm0.002$ in the 1$-$5~keV band, and 0.891$\pm0.002$ in the 3$-$7~keV band ($1\sigma$).
These aperture correction factors depend on the spatial brightness distribution inferred from the XMM-Newton images.
Although energy-band-specific images were used, residual uncertainties associated with the source morphology, spatial spectral variations, background contamination, and PSF modeling may affect both the extended-source ARFs and the aperture corrections.

\input{PKS2155304/background_ratio}
\input{G215_09/background_ratio}

\subsubsection{Resolve}
We applied the additional Resolve event screening based on the pulse rise time and pixel-to-pixel coincidence\cite{Mochizuki_2025}, following the XRISM ABC Guide.
The spectra were extracted with \texttt{xselect} using all pixels except Pixels 12 and 27.
Pixel 12 is a calibration pixel, and Pixel 27 has gain variation characteristics  that differ significantly from those of the other pixels.
We used only Hp (high primary) grade events.

The RMF files, exposure maps, and ARF files were generated with the \texttt{rslmkrmf}, \texttt{xaexpmap}, and \texttt{xaarfgen} commands, respectively.
We used X (extra large) RMFs in this study.
As in the case of Xtend, we 
reset the \texttt{OPTAOFFX} and \texttt{OPTAOFFY} keywords in the exposure map files to zero before running \texttt{xaarfgen}
and generated ARF files for a point source and an extended source for \pks\ and \gtwo, respectively.

The Resolve non-X-ray background (NXB), primarily arising from particle-induced events\cite{Kilbourne_2018, Mochizuki_2025}, was estimated using \texttt{rslnxbgen}.
This tool constructs an observation-specific NXB spectrum from accumulated night-Earth data by weighting the count rates in bins of geomagnetic cutoff rigidity according to the exposure-time distribution of the science observation.
Because the resulting spectrum is a weighted combination of spectra from different rigidity bins, it does not follow Poisson counting statistics.
In the present study, we used this spectrum to estimate the NXB contribution, but did not include the NXB in the spectral fits because the estimated NXB count rates are only 1.3\% and 0.6\% of the source count rates in the 1.8$-$10~keV band for \pks\ and \gtwo, respectively, where the main calibration results are derived.
This choice also avoids introducing an additional systematic uncertainty associated with the NXB estimation, which is outside the scope of the present effective area study.
In the 10.0$-$12.0~keV band, however, the estimated NXB count rate is $\sim20$\% of the source count rate for \pks.
The Resolve flux in this band for \pks\ may therefore include a non-negligible NXB contribution and should be interpreted with caution.

\subsection{NuSTAR}
We downloaded the NuSTAR data from the HEASARC archive.
The ObsIDs are 11001611002 and 11201412002 for \pks\ and \gtwo, respectively.
All data were reprocessed with the \texttt{nupipeline} command with the standard screening criteria using HEASoft 6.36, and the 20260407 version of CalDB.
We extracted the light curve, spectral and response files with the \texttt{nuproducts} command.
The spectral extraction regions were circular regions with radii of 40 and 100 arcsec for \pks\ and \gtwo\, respectively.
The background spectra were extracted from nearby circular regions with a radius of 75 and 200 arcsec for \pks\ and \gtwo\, respectively.
When running \texttt{nuproducts} for \gtwo, we set the \texttt{extended} option to \texttt{yes}.

\subsection{NICER}
We downloaded the NICER data for ObsIDs 6010070112$-$6010070115 for \pks\ from the HEASARC archive.
All data were filtered and calibrated with the \texttt{nicerl2} command using HEASoft 6.36 and the xti20240206 version of CalDB.
We applied two screening criteria following Inoue et al.\cite{Inoue_2024b, Inoue_2025, Inoue_2026}
The overshoot count rate was required to be between 0 and 5 counts s$^{-1}$, and the cutoff rigidity was required to be greater than 1.5 GeV c$^{-1}$.
We extracted the light curve files with \texttt{xselect} after the reprocessing described above.
We then generated ObsID averaged source and background spectra for ObsID 6010070114, which has the longest simultaneous exposure with XRISM, using \texttt{nicerl3-spect} and the 3C50 background model \cite{Remillard_2022}.
We confirmed that the undershoot count rate was below $\sim 5$ counts s$^{-1}$ during most of the observation time of ObsID 6010070114.

In 2023 May, NICER experienced a light leak.
A patch repair was performed in 2025 January.
Therefore, the \pks\ observation in 2023 December was conducted after the onset of the light leak and before the repair.

\subsection{Swift}
We downloaded the Swift data for ObsIDs 00033300055$-$00033300056 and 00053600147 for \pks\ and \gtwo\, respectively, from the HEASARC archive.
All XRT data were reprocessed with the \texttt{xrtpipeline} command using HEASoft 6.36 and the 20260327 version of CalDB.
We extracted the light curves and spectral files with \texttt{xselect} after the reprocessing described above.
The source and background spectra were extracted from circular regions with a radius of 47 and 100 arcsec for \pks\ and \gtwo\, respectively.
We used \texttt{swxpc0to12s6\_20210101v016.rmf}, available in CalDB, as the response file.
We produced the ARF file using \texttt{xrtmkarf}.
When running \texttt{xrtmkarf} for \gtwo, we set the \texttt{extended} option to \texttt{yes}.
For \pks, since both the source and background spectra obtained with Swift contained relatively few counts (Table \ref{tab:PKS2155304_background_ratio}), we grouped them using the \texttt{opt} scheme in \texttt{ftgrouppha} command.\cite{Kaastra_2016}

\subsection{Chandra}
We downloaded the Chandra ACIS data for ObsID 26192 for \gtwo\ from the HEASARC archive.
The data were reprocessed with the \texttt{chandra\_repro} command with the default screening criteria using Chandra Interactive Analysis of Observations (CIAO) version 4.18 \cite{Fruscione_2006} and CalDB version 4.12.4.
We extracted the source and background spectra from the circular region with a radius of 100 arcsec and the rectangular region with a size of $5.5 \times 1.9$ arcmin$^{2}$, respectively, using the \texttt{specextract} command.
We set both the \texttt{weight} and \texttt{weight\_rmf} options in \texttt{specextract} to \texttt{yes}.

\subsection{XMM--Newton}\label{subusubsec:XMM}
We downloaded the XMM--Newton EPIC data for ObsID 0890200101 for \gtwo\ from the HEASARC archive.
This dataset was selected by considering both the exposure time and the effect of soft proton flares on the background.\cite{Fioretti_2024, Mineo_2024}
The MOS and PN data were reprocessed with the \texttt{emchain} and \texttt{epchain} commands, respectively, using XMM--Newton Science Analysis System (SAS) version 22.1.0 and the Current Calibration Files (CCFs) as of 2026 May.
All event screening criteria were set to the default values.
We extracted the source and background spectra from circular regions with radii of 100 arcsec and 200 arcsec, respectively, using the \texttt{evselect} command.
We calculated the background scaling factors with the \texttt{backscale} command.
The RMF and ARF files were generated with the \texttt{rmfgen} and \texttt{arfgen} commands, respectively.
When running \texttt{arfgen}, we set the \texttt{extendedsource}, \texttt{applyabsfluxcorr}, and \texttt{applyxcaladjustment} options to \texttt{yes}.
The \texttt{applyabsfluxcorr} option applies empirically derived corrections to the EPIC effective areas to improve agreement with NuSTAR.
The \texttt{applyxcaladjustment} option applies an additional energy-dependent correction to the MOS effective areas to improve agreement with PN.

\begin{figure}[]
\begin{center}
\includegraphics[width=0.89\textwidth]{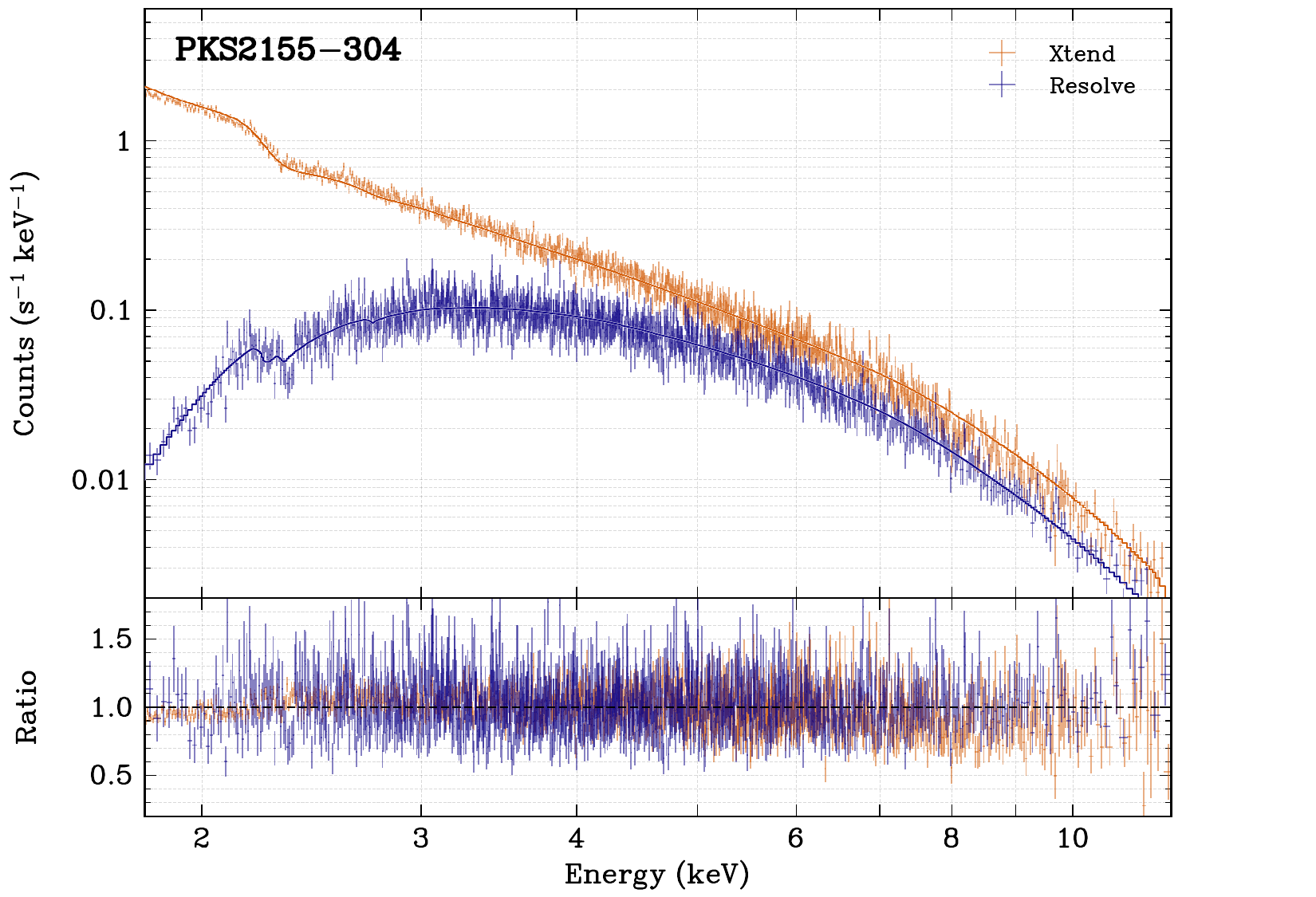}
\caption{
Xtend and Resolve spectra of \pks\ fitted with the absorbed powerlaw model in 1.8$-$12 keV. 
These spectra are extracted from the whole XRISM observations. The error bars represent $1\sigma$ statistical uncertainties.
}
\label{fig:PKS2155304_spectra_intrinsic}
 \end{center}
\end{figure}

\input{PKS2155304/intrinsic_broadband}

\section{Spectral Fitting Procedure}\label{sec:fitting_procedure}
All spectral fits were performed with Xspec version 12.15.1 \cite{Arnaud_1996} and PyXspec 2.1.5 \cite{Gordon_2021}.
We used the Cash statistic \cite{Cash_1979} for spectral fitting.
For spectra with a background spectrum, Xspec automatically applies the W statistic, which accounts for the Poisson statistics of both the source and background spectra.
To evaluate the goodness of fit, we rebinned the spectra after fitting to have at least 30 counts per bin and calculated $\chi^{2}_{\mathrm{red}}$ for the best-fit model obtained with the Cash or W statistic, following the previous cross-calibration study \cite{Madsen_2017}.
For absorption models, we adopted the photoelectric absorption cross-sections of Verner et al. and the abundance table of Wilms et al.\cite{Verner_1996,Wilms_2000}

\subsection{\pks}
First, the \pks\ spectra obtained with XRISM over the full observation interval were fitted in broad and narrow energy bands to examine the intrinsic calibration of the XRISM instruments.
We adopted an absorbed power-law model, \texttt{tbabs$\times$powerlaw}, with the Galactic column density $N_{\mathrm{H}} = 1.42 \times 10^{20}$ cm$^{-2}$ \cite{Dickey_1990}.
We fixed $N_{\mathrm{H}}$ to this value because allowing it to vary introduces degeneracy with the power-law photon index, as pointed out by Madsen et al. \cite{Madsen_2017}.
This degeneracy makes comparisons among different satellites difficult.

\begin{figure}[t]
\begin{center}
\includegraphics[width=1.0\textwidth]{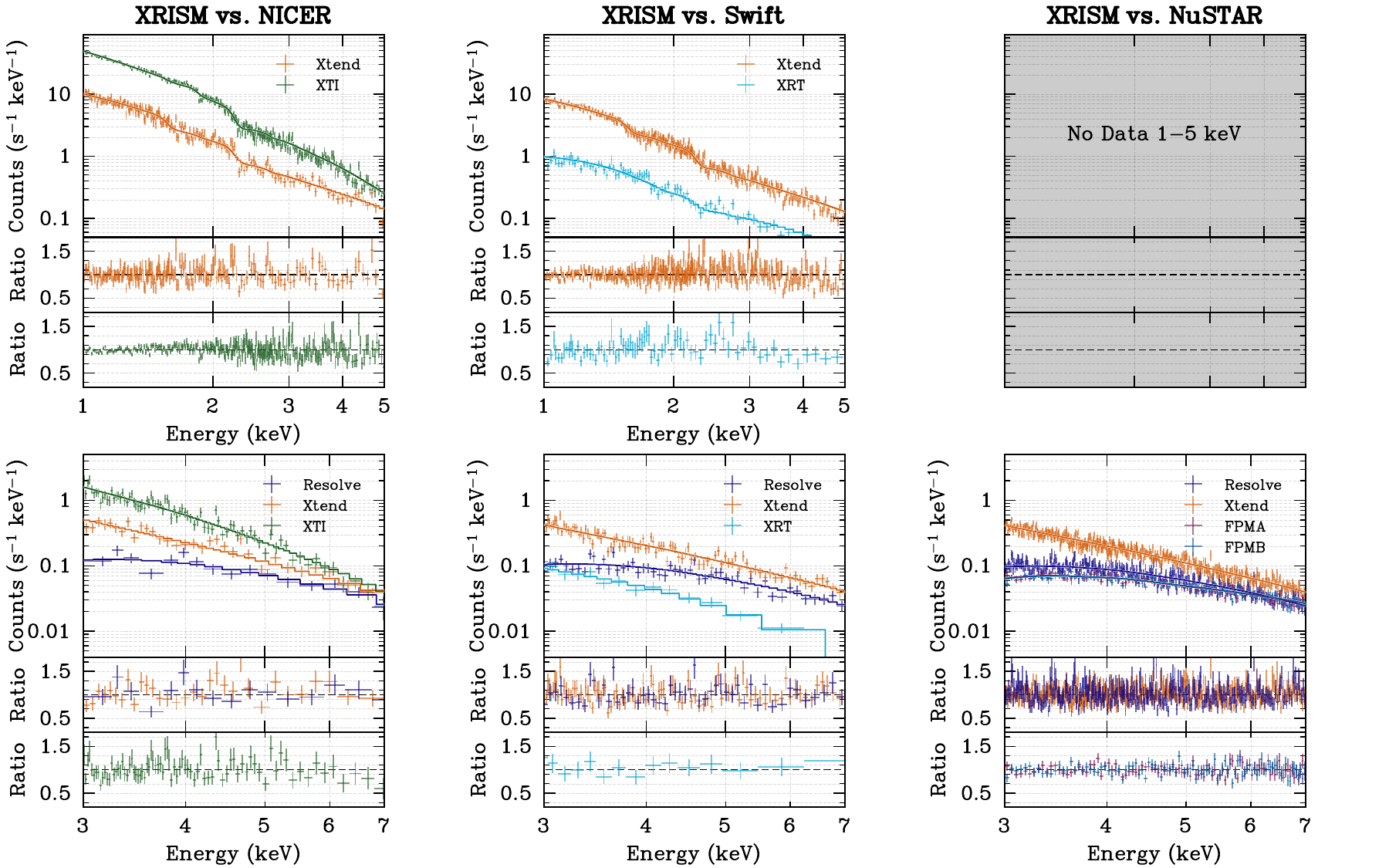}
\caption{
X-ray spectra of \pks\ along with the best-fit absorbed power-law model for each spectrum.
The left, center, and right columns show comparisons of the XRISM spectra with the NICER, Swift, and NuSTAR spectra, respectively.
For each comparison, the XRISM spectral fit was performed using a spectrum extracted from the observation periods overlapping with each satellite.
The upper and lower rows show the 1--5 keV and 3--7 keV bands, respectively.
All spectra are shown after being grouped to have 30 counts per bin.
The error bars represent $1\sigma$ statistical uncertainties.
The upper-right panel is left blank because NuSTAR does not cover the full 1$-$5~keV band and was therefore not included in the 1$-$5~keV spectral analysis.
}
\label{fig:PKS2155304_spectra}
 \end{center}
\end{figure}

We first fitted the broadband 1.8$-$12.0~keV Xtend and Resolve spectra to determine the overall spectral shape, in particular the photon index (Figure~\ref{fig:PKS2155304_spectra_intrinsic}).
Using the broadband best-fit models, we then calculated the fluxes in the 1.8$-$2.3~keV, 2.3$-$4.0~keV, 4.0$-$6.0~keV, 6.0$-$8.0~keV, 8.0$-$10.0~keV, and 10.0$-$12.0~keV bands with the \texttt{flux} command in XSPEC.
These fluxes represent the values expected in each energy band from the broadband spectral model.
We then fitted each narrow band independently with the photon index fixed to the broadband best-fit value, allowing the normalization to vary.
The comparison between the narrow band fluxes and those predicted by the broadband model was conducted to examine energy dependent deviations from the broadband spectral calibration.
The narrow energy bands were selected so that none of them crosses an edge in the effective area (Figure~\ref{fig:effective_area}).
Tables~\ref{tab:PKS2155304_intrinsic_broadband} and \ref{tab:PKS2155_intrinsic_narrowband} summarize the broadband and narrow band results, respectively.

\input{PKS2155304/intrinsic_narrowband}
\input{PKS2155304/cross}

Next, to compare XRISM with the other satellites, we fitted the spectra obtained during the observation periods overlapping with each satellite (Table \ref{tab:pks_common_GTI}).
The fits were performed in the 1$-$5 keV and 3$-$7 keV bands, which were adopted in Madsen et al.\cite{Madsen_2017}, using the absorbed power-law model (Figure \ref{fig:PKS2155304_spectra}).
The best-fit parameters are summarized in Table \ref{tab:PKS2155304_cross}.
Resolve and NuSTAR were not included in the 1$-$5 keV fits because their lower energy limits are 1.7 keV\cite{Midooka_2021, Kelley_2025} and 3 keV\cite{Harrison_2013}, respectively.

\begin{figure}[t]
\begin{center}
\includegraphics[width=0.9\textwidth]{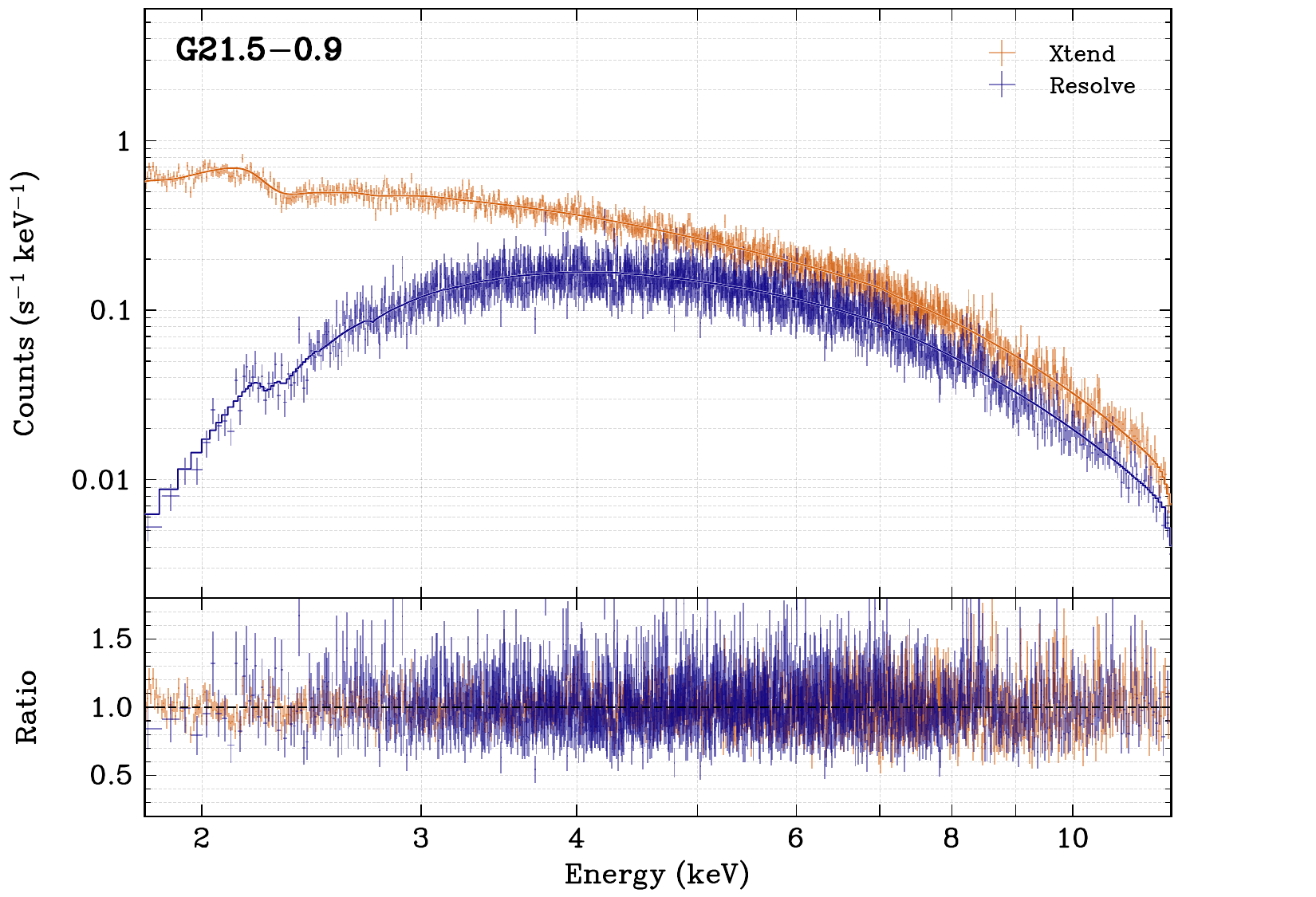}
\caption{
Xtend and Resolve spectra of \gtwo\ fitted with the absorbed powerlaw model in 1.8$-$12 keV. $N_{\mathrm{H}}$ was left free.
The spectra are extracted from the whole observations.
The error bars represent $1\sigma$ statistical uncertainties.
}
\label{fig:G215_09_spectra_intrinsic}
 \end{center}
\end{figure}

\subsection{\gtwo}

\begin{figure}[]
\begin{center}
\includegraphics[width=0.85\textwidth]{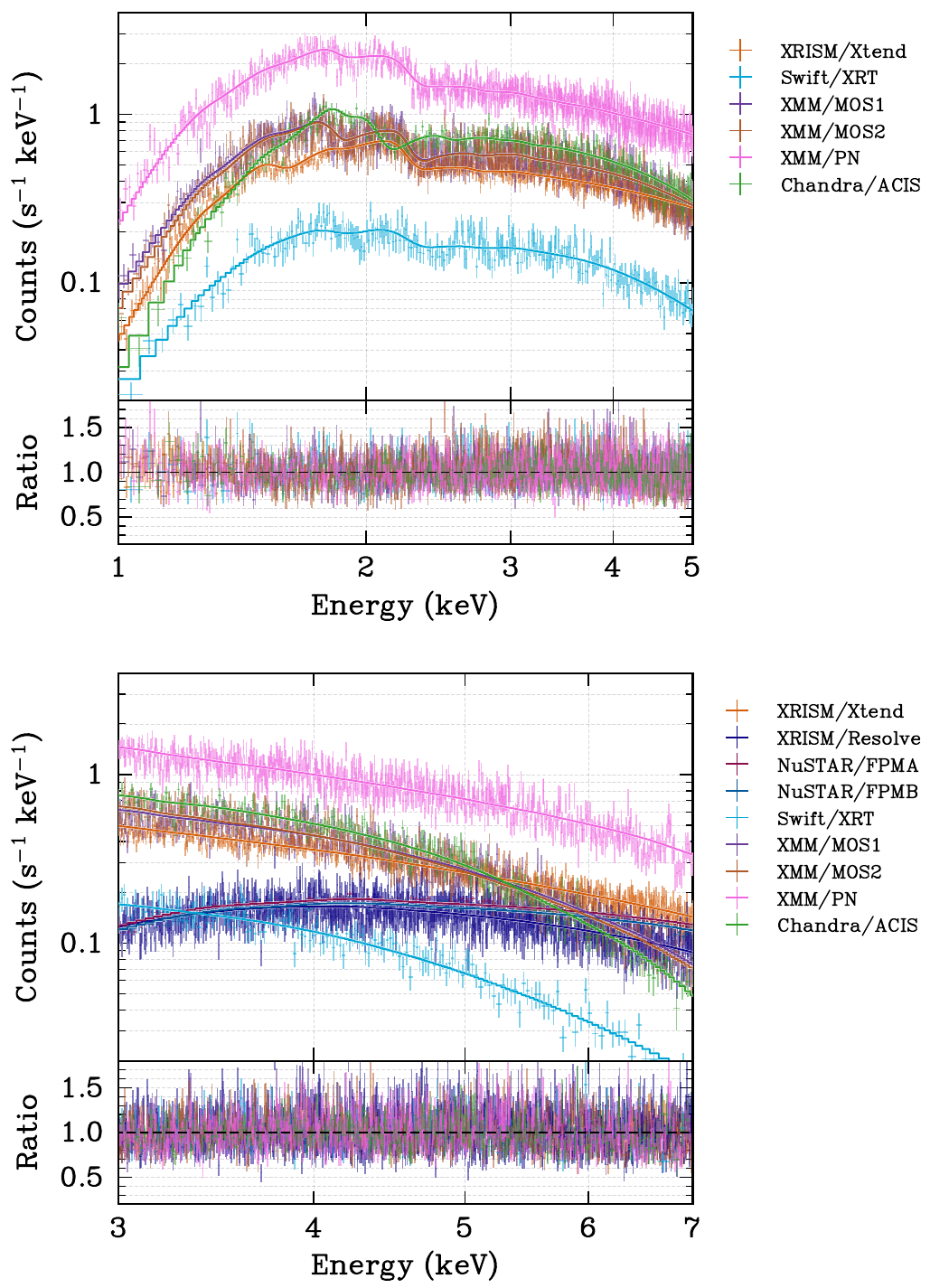}
\caption{
X-ray spectra of \gtwo\ along with the best-fit absorbed power-law model for each spectrum.
XRISM spectra are extracted from the whole observations.
The left and right panels show the 1--5 keV and 3--7 keV bands, respectively.
All spectra are shown after being grouped to have 30 counts per bin.
The error bars represent $1\sigma$ statistical uncertainties.
}
\label{fig:G215_09_spectra}
 \end{center}
\end{figure}

For \gtwo, as for \pks, we first fitted the XRISM spectra in the broadband and narrow bands (Figure \ref{fig:G215_09_spectra_intrinsic}), and then fitted the spectra obtained with the other satellites (Figure \ref{fig:G215_09_spectra}).
Although some previous studies used an absorbed broken power-law model for \gtwo\ \cite{Nynka_2014, Hitomi_2018}, we adopted an absorbed power-law model, \texttt{tbabs$\times$powerlaw}.
Since the break energy in the broken power-law model lies between 7 and 9 keV \cite{Nynka_2014, Hitomi_2018}, determining the photon indices on both sides of the break requires broadband spectral fitting extending above 20 keV.
For the relatively narrow energy bands considered in this study, namely 1.8$-$12 keV, 1$-$5 keV, and 3$-$7 keV, an absorbed power-law model is sufficient.
Furthermore, the broken power-law model should ideally be combined with an additional thermal component, which would make the model more complex\cite{Hitomi_2018}.

\input{G215_09/intrinsic_broadband}

To avoid degeneracy with the power-law photon index, we initially attempted to fix $N_{\mathrm{H}}$.
However, \gtwo\ is strongly absorbed, and fixing $N_{\mathrm{H}}$ to the Galactic value did not provide acceptable fits in the 1.8$-$12~keV and 1$-$5~keV bands, where the spectral shape is sensitive to absorption below 3~keV.
We therefore left $N_{\mathrm{H}}$ free in these fits, as was also done in the previous cross-calibration study with \gtwo \cite{Tsujimoto_2011}.
In the narrow band fits, $N_{\mathrm{H}}$ was fixed to the broadband best-fit values for Xtend and Resolve, respectively, because the individual narrow bands do not provide sufficient leverage to constrain both $N_{\mathrm{H}}$ and the photon index independently.
For the 3$-$7~keV fits, where the effect of photoelectric absorption is relatively small, we fixed it to the Galactic value of $N_{\mathrm{H}} = 1.23 \times 10^{22}$~cm$^{-2}$ \cite{HI4PI_2016}.
The best-fit parameters of the XRISM spectral analysis in the broadband and narrow bands are summarized in Tables~\ref{tab:G215_09_intrinsic_broadband} and \ref{tab:G215_09_intrinsic_narrowband}, respectively.
Table~\ref{tab:G215_09_cross} compares the best-fit parameters among all satellites in the 1$-$5 keV and 3$-$7 keV bands.

\input{G215_09/intrinsic_narrowband}
\input{G215_09/cross}

\section{Calibration Results}\label{sec:calibration_results}

\subsection{XRISM intrinsic calibration}
\begin{figure}[t]
\begin{center}
\includegraphics[width=0.75\textwidth]{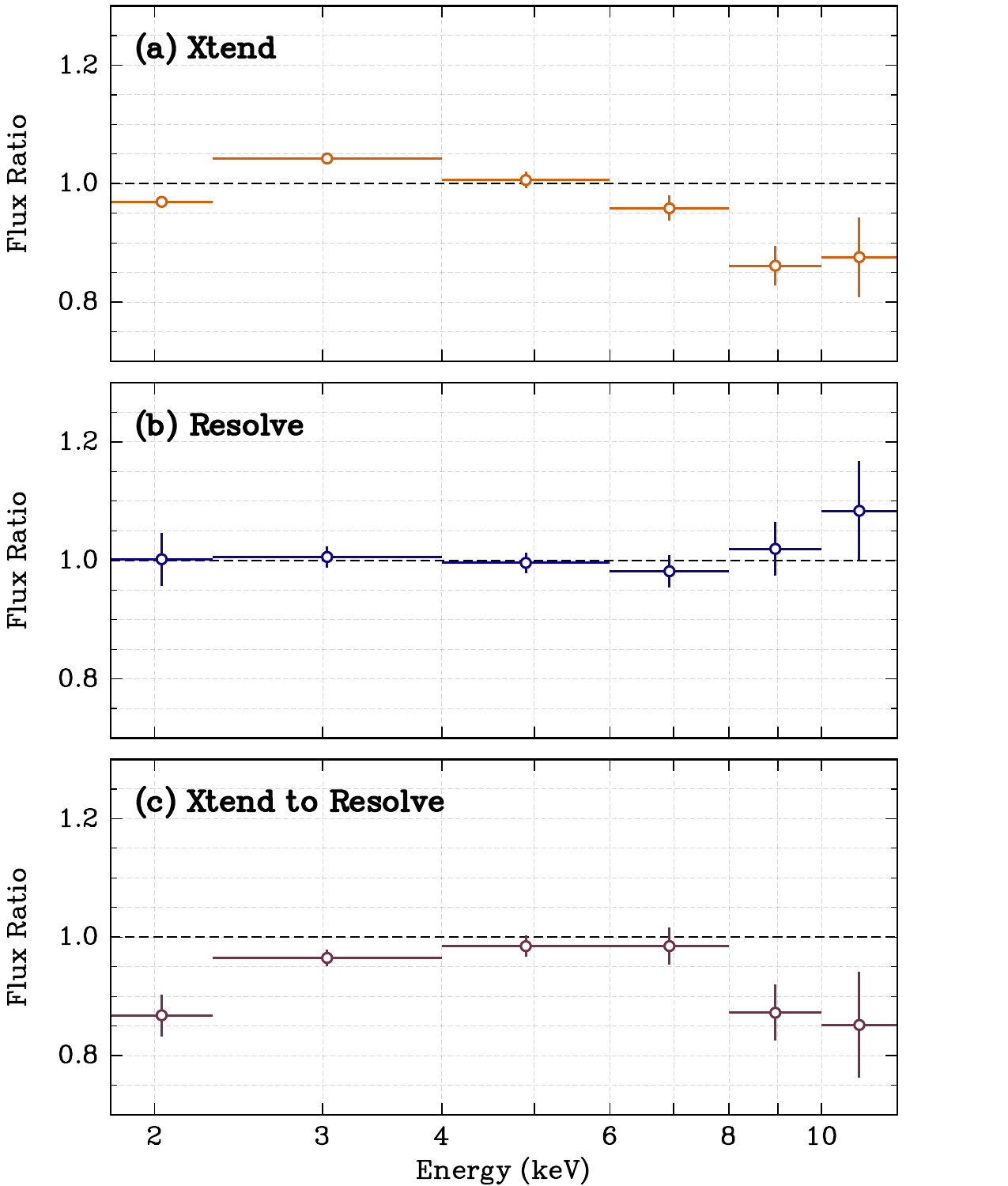}
\caption{
XRISM intrinsic flux calibration for \pks.
Panel (a) shows the Xtend flux ratio of the narrow band fitting results to the values calculated from the broadband best-fit model.
Panel (b) shows the same ratio as panel (a) for Resolve.
Panel (c) shows the flux ratio of Xtend to Resolve obtained from the narrow band fitting.
The numbers in these plots are summarized in Table \ref{tab:PKS2155_304_ratio}.
}
\label{fig:PKS2155304_intrinsic_calibration}
 \end{center}
\end{figure}

\begin{figure}[t]
\begin{center}
\includegraphics[width=0.75\textwidth]{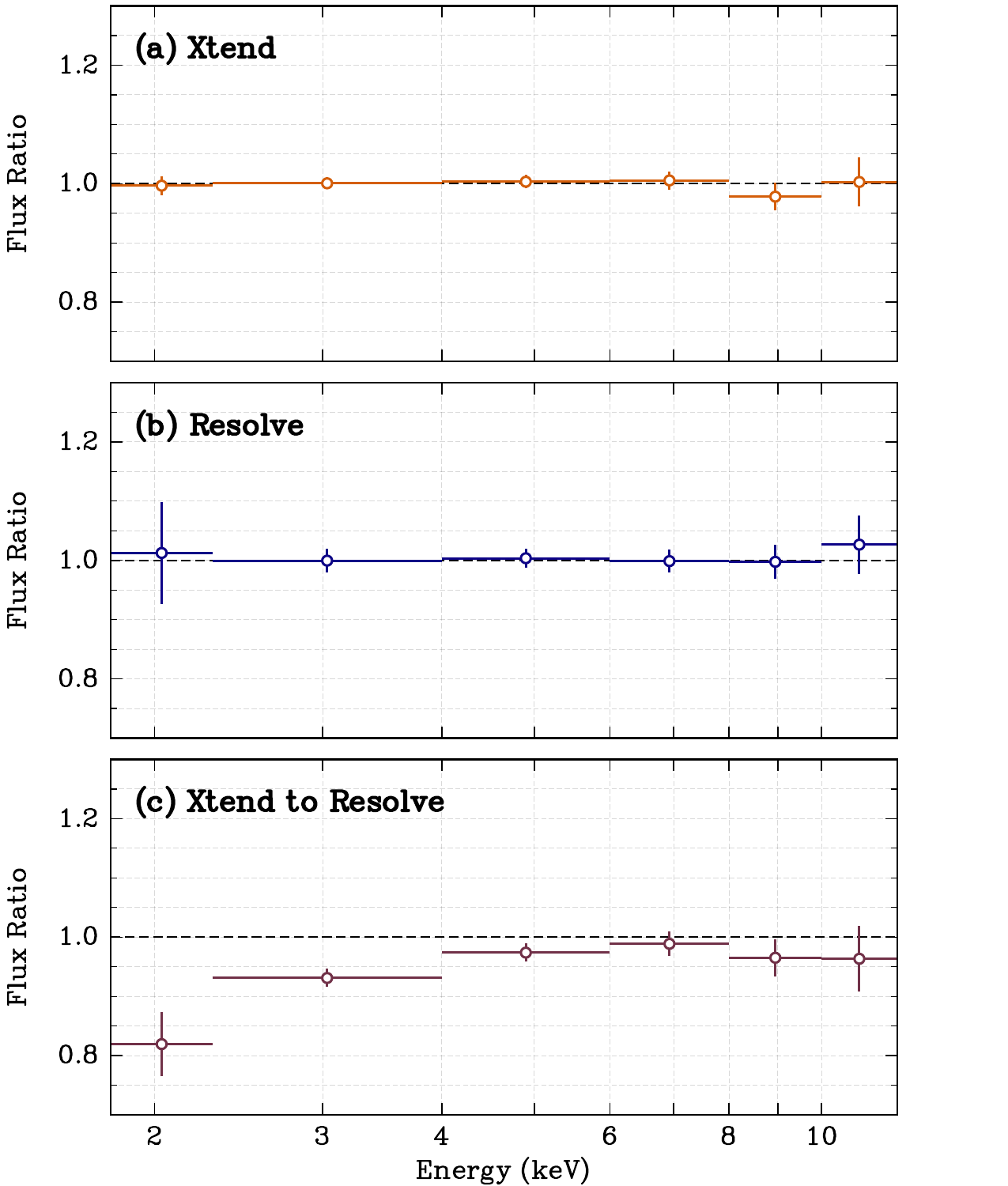}
\caption{
Same as Figure \ref{fig:PKS2155304_intrinsic_calibration} for \gtwo.
The numbers in these plots are summarized in Table \ref{tab:G215_09_ratio}.
}
\label{fig:G215_09_intrinsic_calibration}
 \end{center}
\end{figure}

Figure \ref{fig:PKS2155304_intrinsic_calibration} and \ref{fig:G215_09_intrinsic_calibration} show the results of XRISM intrinsic flux calibration for \pks\ and \gtwo\, respectively.
For Xtend, the fluxes obtained in the narrow bands agree with those derived from the broadband model within 14\% for \pks\ and within 2\% for \gtwo\ (Table \ref{tab:PKS2155_304_ratio} and \ref{tab:G215_09_ratio}).
For Resolve, the corresponding agreement is within 8\% for \pks\ and within 3\% for \gtwo\ (Table \ref{tab:PKS2155_304_ratio} and \ref{tab:G215_09_ratio}). 
Thus, the narrow-to-broadband flux agreement is better for \gtwo\ than for \pks\ in the present observations, although the origin of this difference is unclear.
It may reflect differences in the source spectra, variability, statistical quality, and background contributions.

The flux ratio between Xtend and Resolve shows that Resolve tends to yield higher fluxes than Xtend in all energy bands for both sources.
For \pks, this tendency is particularly pronounced below 2.3 keV and above 8.0 keV, as shown in Table~\ref{tab:PKS2155_304_ratio}.
The largest difference is found in the 10.0$-$12.0 keV band, where Xtend yields a flux that is 15\% lower than that of Resolve.
In contrast, the flux difference between Xtend and Resolve is relatively small in the 2.3 to 8.0 keV band, where the two instruments agree within 4\%.
For \gtwo, the Xtend flux is 18\% lower than the Resolve flux below 2.3 keV, while the discrepancy between Xtend and Resolve remains within 7\% in the 2.3$-$8.0 keV band, as shown in Table~\ref{tab:G215_09_ratio}.
This trend is similar to that observed for \pks.
In contrast, the discrepancy between Xtend and Resolve remains within 4\% above 8.0 keV for \gtwo.
The agreement between Xtend and Resolve at high energies is therefore better for \gtwo\ than for \pks.

For both sources, Resolve yields fluxes more than 10\% higher than those of Xtend below 2.3 keV, while Xtend and Resolve agree within 1 to 7\% in the 2.3 to 8.0 keV band.
This trend is consistent with that reported by the XRISM Collaboration et al.\ for NGC~3783\cite{xrism_2025}.
Part of the 1.8$-$2.3~keV band discrepancy could be caused by the Resolve NXB contribution as the effective area decreases toward lower energies.
However, in the 1.8$-$2.3~keV band, the estimated NXB count rates are $\sim 2$\% and $\sim 3$\% of the source count rates for \pks\ and \gtwo, respectively.
The NXB contribution alone therefore cannot explain the more than 10\% higher Resolve fluxes.
The remaining discrepancy is likely dominated by uncertainties in the Resolve effective area because the ground calibration of the Resolve gate valve was performed only above 2.6~keV.\cite{Midooka_2021}
At the other end of the energy range, the lower Xtend flux relative to Resolve in the 10.0$-$12.0~keV band for \pks\ may be partly attributable to a non-negligible NXB contribution to the Resolve spectrum, which was not subtracted in the present analysis.

\input{PKS2155304/ratio}
\input{G215_09/ratio}

\subsection{Cross-calibration}

\begin{figure}[t]
\begin{center}
\includegraphics[width=1.0\textwidth]{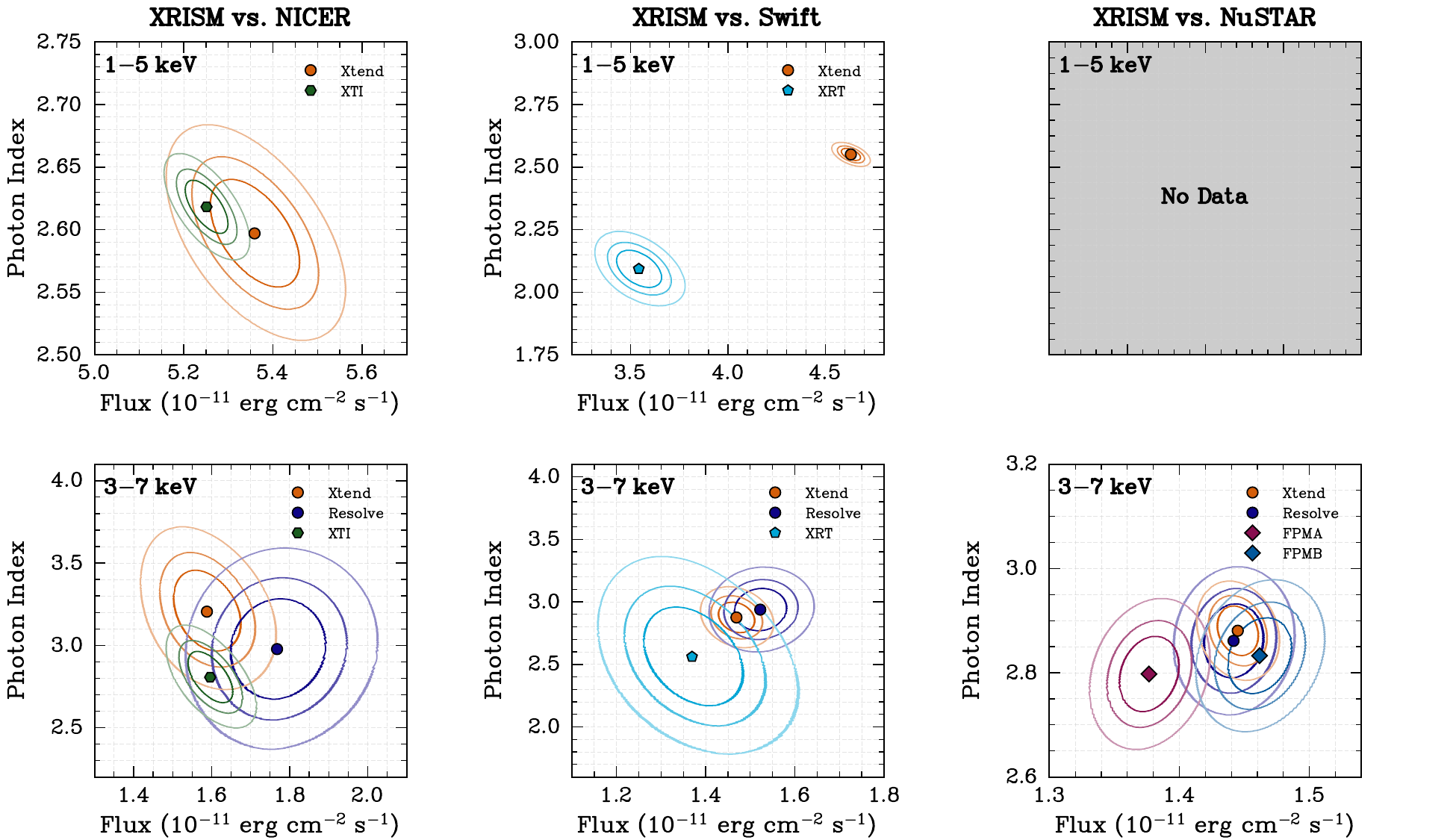}
\caption{
Contour plots of flux versus photon index for \pks.
The contours indicate the 68\%, 90\%, and 99\% confidence regions from the inside outward.
The left, center, and right columns show comparisons of the XRISM results with those of NICER, Swift, and NuSTAR, respectively.
The upper and lower rows show the results in the 1$-$5 keV and 3$-$7 keV bands, respectively.
The upper-right panel is left blank because NuSTAR does not cover the full 1$-$5~keV band and was therefore not included in the 1$-$5~keV spectral analysis.
}
\label{fig:PKS2155304_flux_gamma_contour}
 \end{center}
\end{figure}

\input{PKS2155304/cross_ratio}

To assess the calibration agreement among the satellites, we constructed confidence contours in the flux and photon index plane.
We first generated confidence contours in the normalization and photon index of \texttt{powerlaw} plane using the \texttt{steppar} command in Xspec.
We then converted them into flux and photon index contours using the \texttt{flux} command. 
Then, the fluxes represent the absorbed values.

Figure~\ref{fig:PKS2155304_flux_gamma_contour} and Table~\ref{tab:PKS2155304_cross_ratio} show the confidence contours and flux ratios for \pks, respectively.
All available XRISM comparisons with NICER and NuSTAR are statistically consistent.
Xtend and NICER are consistent in the 1$-$5~keV band, while both Xtend and Resolve are consistent with NICER and NuSTAR in the 3$-$7~keV band.
The fluxes obtained with Xtend and NICER agree within 2\%, while those obtained with Resolve and NICER agree within 11\%.
The fluxes obtained with Xtend and NuSTAR agree within 5\%, and those obtained with Resolve and NuSTAR also agree within 5\%.
In contrast, the flux discrepancy between XRISM and Swift reaches up to 31\% in 1$-$5 keV.
Uchida et al.\ reported that Xtend yielded a flux approximately 20\% higher than that of Swift using observations of 3C~273.\cite{Uchida_2025}
We find the same tendency for XRISM to yield higher fluxes than Swift, although the discrepancy is larger for \pks.
In addition to the flux discrepancy, the photon indices obtained with Xtend and XRT in the 1$-$5 keV band are not consistent within their statistical uncertainties, with XRT yielding a photon index  $\sim 20$\% smaller than that obtained with Xtend.
Madsen et al. also reported a systematically harder spectrum in the 1$-$5~keV band with Swift/XRT than with Suzaku and XMM-Newton, in their cross-calibration study with \pks.\cite{Madsen_2017}
However, the discrepancies in photon index found in the present study are larger than those reported by Madsen et al.\cite{Madsen_2017}

\begin{figure}[t]
\begin{center}
\includegraphics[width=1.0\textwidth]{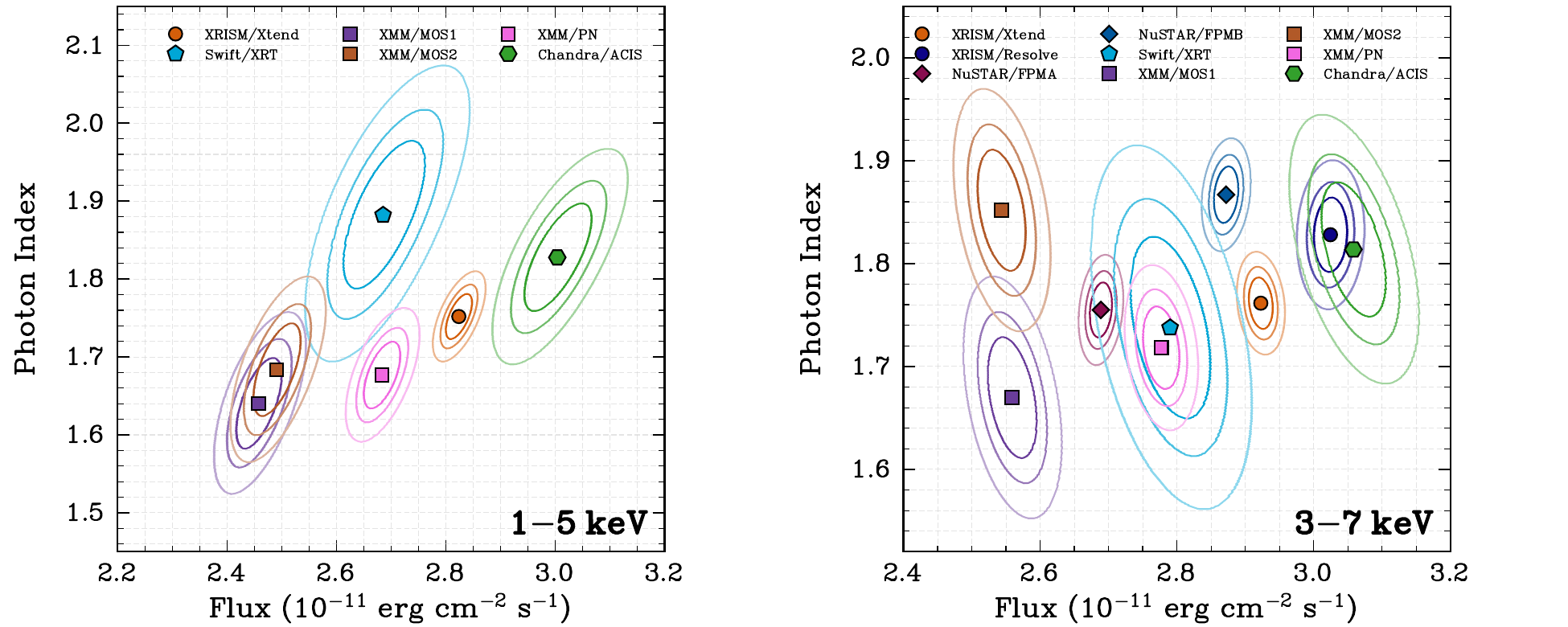}
\caption{
Contour plots of flux versus photon index for \gtwo.
The contours indicate the 68\%, 90\%, and 99\% confidence regions from the inside outward.
The left and right columns show the results in the 1$-$5 keV and 3$-$7 keV bands, respectively.
}
\label{fig:G215_09_flux_gamma_contour}
 \end{center}
\end{figure}

\input{G215_09/cross_ratio}

Figure~\ref{fig:G215_09_flux_gamma_contour} and Table~\ref{tab:G215_09_cross_ratio} show the confidence contours and flux ratios for \gtwo, respectively.
The Xtend and Swift results are statistically consistent in 3$-$7 keV bands, with fluxes agreeing within 5\%.
The Resolve and Chandra results are statistically consistent in 3$-$7 keV bands, with fluxes agreeing within 1\%.
None of the 99\% confidence contours obtained with the other X-ray satellites overlap with the XRISM contours.
The flux discrepancy between XRISM and NuSTAR reaches up to 12\%, which is larger than the 5\% discrepancy found for \pks.
In contrast, the flux discrepancy between XRISM and Swift reaches up to 8\%, which is smaller than the 31\% discrepancy found for \pks.
The flux discrepancy between XRISM and XMM--Newton MOS2 reaches 19\%, which is the largest among these instrument pairs.

Tsujimoto et al.\ \cite{Tsujimoto_2011} found flux differences for \gtwo\ of up to 20\% in the 2 to 8 keV band and 46\% in the 15 to 50 keV band among Chandra, INTEGRAL, RXTE, Suzaku, Swift, and XMM--Newton.
The largest discrepancy found in this study is therefore comparable to that reported by Tsujimoto et al.\cite{Tsujimoto_2011}
For \gtwo, residual effects of the different instrumental PSFs acting on its extended emission and spatially varying spectrum may contribute to the observed discrepancies, in addition to effective area calibration uncertainties.
Spatial variations in the diffuse Galactic background may also leave residuals after background subtraction, although the measured area-scaled background count fractions are small for the imaging spectra listed in Table~\ref{tab:G215_09_background_ratio}.
Localized variability near the pulsar has been reported \cite{Tsujimoto_2011, Guest_2020}, but the variable structures were estimated to contribute $\lesssim 1\%$ of the total flux in the study of Tsujimoto et al.\ \cite{Tsujimoto_2011}.
Because the observations with different instruments were not simultaneous, the present comparison alone cannot disentangle possible long-term source variability from instrumental systematic effects.

We note that $N_{\mathrm{H}}$ and the photon index are correlated when both parameters are allowed to vary, for the spectrum of \gtwo\ in 1$-$ 5 keV.
Therefore, the agreement of the best-fit photon indices between Xtend and other satellites in 1$-$5 keV for \gtwo\ should be interpreted with this degeneracy in mind and does not necessarily imply that the photon indices are independently constrained to the same value.
In the present study, the main cross-calibration conclusions are based on the flux comparison rather than on the photon index alone.

\section{Summary}\label{sec:summary}
We investigated the cross-calibration status of XRISM with NuSTAR, NICER, Swift, XMM--Newton, and Chandra using the point source \pks\ and the extended source \gtwo.
For \pks, our results are as follows.
\begin{enumerate}
    \item The Xtend and Resolve fluxes agree within 13\%, 4\%, and 15\% in the 1.8$-$2.3 keV, 2.3$-$8.0 keV, and 8.0$-$12.0 keV bands, respectively. The result in the 10.0$-$12.0~keV band should be interpreted with caution because the Resolve spectrum may include a non-negligible NXB contribution.
    \item All available comparisons with NICER and NuSTAR are statistically consistent. Xtend and NICER are consistent in the 1$-$5~keV band, while both XRISM instruments are consistent with NICER and NuSTAR in the 3$-$7~keV band.
    \item XRISM and Swift show a flux discrepancy of up to 31\% in 1$-$5 keV. A similar discrepancy of approximately 20\% between XRISM and Swift was also reported for 3C~273.\cite{Uchida_2025}
\end{enumerate}
For \gtwo, our results are as follows.
\begin{enumerate}
    \item The Xtend and Resolve fluxes agree within 18\% in the 1.8$-$2.3 keV band and within 7\% in the 2.3$-$12.0 keV band.
    \item The Xtend and Resolve results are statistically consistent with those of Swift and Chandra, respectively, in 3$-$7 keV.
    \item NuSTAR yields fluxes up to 12\% lower than those obtained with XRISM.
    \item Swift yields fluxes up to 8\% lower than those obtained with XRISM.
    \item XMM--Newton yields fluxes up to 19\% lower than those obtained with XRISM.
\end{enumerate}

The flux discrepancies between XRISM and other satellites found in this study are comparable to those reported in previous cross-calibration studies using \pks\ and \gtwo.\cite{Tsujimoto_2011, Madsen_2017}.
The flux discrepancies between Xtend and Resolve below 2.3 keV and above 10.0 keV are likely dominated by uncertainties in the effective area calibration with gate valve closed and the NXB contribution, respectively.
To quantify the Resolve NXB contribution better in future work, we would include the NXB model in fits to data when the NXB contribution is expected to be significant.  
To reduce the NXB uncertainty further, we would exclude data obtained when the cutoff rigidity is less than 6 GV.  
The Resolve NXB at low cutoff rigidities shows more variability than in other portions of the orbit.

Residual calibration uncertainties are present in all of the participating instruments, and previous cross-calibration studies also suggest that no X-ray observatory is perfectly calibrated \cite{Tsujimoto_2011,Madsen_2017}.
The purpose of this study is to quantify these cross-calibration differences by extending comparisons among X-ray observatories to include XRISM, a recent addition to the fleet.
For an extended source such as \gtwo, differences in the instrumental PSFs can affect the measured fluxes and photon indices by mixing emission from spatial regions with different spectral properties \cite{Tsujimoto_2011}.
For XRISM, this effect is modeled through ray tracing using XMM-Newton input images extending beyond the nominal 100~arcsec flux aperture.
However, finite systematics between the complex model of the XMA and XMA ground calibration impact the accuracy of accounting for PSF effects on the spatial distribution of source flux, especially for extended sources.

Both the \pks\ and \gtwo\ observations with XRISM were conducted within six months of launch.
Three coordinated observations of the high luminosity quasar 3C~273 with XRISM, XMM--Newton, Chandra, and NuSTAR were also conducted for effective area cross-calibration in 2024 January, 2025 January, and 2026 January.
The results of these observations will be presented in T\"{u}mer et al. (in prep.) that focus on the evolution of effective area cross-calibration status of these observatories in the 1$-$5, 3$-$7 and 3$-$12~keV energy bands as well the status of the intrinsic calibration of Xtend and Resolve over the years.

\subsection* {Code, Data, and Materials Availability} 
All data analyzed in this article were retrieved from the publicly available DARTS and HEASARC archive. The processed data are available from the corresponding author {\color{blue} inoue@cr.scphys.kyoto-u.ac.jp} on request.

\subsection* {Acknowledgments}
This research has made use of data and/or software provided by the High Energy Astrophysics Science Archive Research Center (HEASARC), which is a service of the Astrophysics Science Division at NASA/GSFC.
We acknowledge the International Astronomical Consortium for High Energy Calibration (IACHEC) for its coordination of the cross-calibration campaign.
This research is supported by JSPS Core-to-Core Program (grant number: JPJSCCA20220002) and JSPS KAKENHI grant No. 26H00832 (H.U.), 25H02183 (H.U.), 24KJ1483 (S.I.), and JP26H01396 (Y.T.).
The work was partially supported by NASA under award number 80GSFC24M0006.
Part of this work was performed under the auspices of the U.S. Department of Energy by Lawrence Livermore National Laboratory under Contract DE-AC52-07NA27344.
ChatGPT (OpenAI) 5.6 was used to assist with English-language editing, grammar correction, and the development and debugging of portions of the code. 
AI was not used for data collection or to generate figures directly. 
All AI-assisted code and text were reviewed and verified by the authors.

\subsection* {Disclosures}
The authors declare that there are no financial interests, commercial affiliations, or other potential conflicts of interest that could have influenced the objectivity of this research or the writing of this paper.


\bibliographystyle{spiejour}
\bibliography{report}


\vspace{2ex}\noindent\textbf{Shun Inoue} is a PhD student at Kyoto University. He received his BS and MS degrees in science from Kyoto University in 2022 and 2024, respectively.  
His research interests include stars, radiative transfer calculations, and X-ray instruments.
He is a student member of SPIE.

\listoffigures
\listoftables

\end{spacing}
\end{document}

%% file: PKS2155304/observation_log.tex
\begin{table}[]
\centering
\caption{Observation log of \pks\ during the coordinated campaign in 2023 December.}
\label{tab:pks_obs_log}
\begin{threeparttable}
\begin{spacing}{1.1}
\begin{tabular}{ccccr}
\hline
Mission & ObsID & Instruments & Observation start & Exposure$^{*}$ \\
 & & & (UT) & (ks) \\ \hline
\multirow{2}{*}{XRISM} & \multirow{2}{*}{000127000} & Xtend & 2023-12-07 01:27:51 & 84.4 \\
 & & Resolve & 2023-12-07 01:23:12 & 101.2 \\ \hline
\multirow{2}{*}{NuSTAR} & \multirow{2}{*}{11001611002} & FPMA & 2023-12-07 22:46:09 & 42.2 \\
 & & FPMB & 2023-12-07 22:46:09 & 42.2 \\ \hline
\multirow{4}{*}{NICER} & 6010070112 & XTI & 2023-12-05 20:27:52 & 0.7 \\
 & 6010070113 & XTI & 2023-12-06 05:55:00 & 0.2 \\
 & 6010070114 & XTI & 2023-12-07 03:28:33 & 1.7 \\
 & 6010070115 & XTI & 2023-12-08 13:37:42 & 0.1 \\ \hline
\multirow{2}{*}{Swift} & 00033300055 & XRT & 2023-12-07 23:22:32 & 1.0 \\
 & 00033300056 & XRT & 2023-12-08 04:08:06 & 3.5 \\ \hline
\end{tabular}
\begin{tablenotes}
\footnotesize
\item[$^{*}$] Effective exposure after the standard screening.
\end{tablenotes}
\end{spacing}
\end{threeparttable}
\end{table}

%% file: PKS2155304/gti.tex
\begin{table}[]
\centering
\caption{Time intervals used to extract the XRISM spectra of \pks\ for comparison with each satellite.}
\label{tab:pks_common_GTI}
\begin{spacing}{1.1}
\begin{tabular}{cccr}
\hline
Mission & Interval Start & Interval End & Duration \\
 & (MJD) & (MJD) & (ks) \\ \hline
\multirow{3}{*}{NICER} & 60285.14790 & 60285.15519 & 0.6 \\
 & 60285.47248 & 60285.47812 & 0.5 \\
 & 60285.79484 & 60285.80102 & 0.5 \\ \hline
\multirow{3}{*}{Swift} & 60286.17136 & 60286.18974 & 1.5 \\
 & 60286.23850 & 60286.25598 & 1.5 \\
 & 60286.31182 & 60286.31878 & 0.6 \\ \hline
NuSTAR & 60285.95418 & 60286.92823 & 84.2 \\ \hline
\end{tabular}
\end{spacing}
\end{table}

%% file: G215_09/observation_log.tex
\begin{table}[]
\centering
\caption{Observation log of \gtwo\ for XRISM and the archival data used in this study.}
\label{tab:gtwo_obs_log}
\begin{threeparttable}
\begin{spacing}{1.1}
\begin{tabular}{ccccr}
\hline
Mission & ObsID & Instruments & Observation start & Exposure$^{*}$ \\
 & & & (UT) & (ks) \\ \hline
\multirow{2}{*}{XRISM} & \multirow{2}{*}{100001010} & Xtend & 2024-03-17 02:20:46 &  57.9 \\
 & & Resolve & 2024-03-17 02:47:40 &  63.8 \\ \hline
& & FPMA
& 2026-02-22 18:40:29
& 103.5 \\
\multirow{-2}{*}{NuSTAR}
& \multirow{-2}{*}{11201412002}
& FPMB
& 2026-02-22 18:40:29
& 102.6 \\ \hline
 \multirow{3}{*}{XMM Newton} & \multirow{3}{*}{0890200101} & MOS1 & 2021-03-10 00:39:19 & 11.4 \\
 & \multirow{3}{*}{} & MOS2 & 2021-03-10 00:39:41 & 11.4 \\
 & \multirow{3}{*}{} & PN & 2021-03-10 01:05:01 & 8.4 \\ \hline
 Chandra & 26192  & ACIS & 2022-02-24 10:26:31 & 9.9 \\ \hline
Swift & 00053600147  & XRT & 2022-02-17 18:04:16 &  20.1 \\
 \hline
\end{tabular}
\begin{tablenotes}
\footnotesize
\item[$^{*}$] Effective exposure after the standard screening.
\end{tablenotes}
\end{spacing}
\end{threeparttable}
\end{table}

%% file: PKS2155304/psf.tex
\begin{table}[]
\centering
\caption{
Half-power diameters (HPDs) of the point-spread functions (PSFs) and radii of the circular source extraction regions adopted for \pks.
NICER/XTI is excluded because it is a non-imaging detector.
The HPD values are taken from Uchida et al.\ \cite{Uchida_2025} for Xtend, Hayashi et al.\ \cite{Hayashi_2024} for Resolve, Harrison et al.\ and Madsen et al.\ \cite{Harrison_2013,Madsen_2015b} for NuSTAR/FPMA and FPMB, and Burrows et al.\ \cite{Burrows_2005} for Swift/XRT.
\label{tab:PKS2155_304_psf}
}
\begin{tabular}{crr}
\hline
          & PSF HPD  & Radius   \\
          & (arcsec) & (arcsec) \\ \hline
Xtend     & 84       & 120      \\
Resolve   & 78       & FOV      \\
FPMA/FPMB & 58       & 40       \\
XRT       & 18       & 47       \\ \hline
\end{tabular}
\end{table}

%% file: G215_09/psf.tex
\begin{table}[]
\centering
\caption{
Same as Table \ref{tab:PKS2155_304_psf} for \gtwo. HPD values are taken from XMM-Newton Users Handbook for XMM/MOS1, MOS2, and PN, and Weisskopf et al.\cite{Weisskopf_2002} for Chandra/ACIS.
\label{tab:G215_09_psf}
}
\begin{tabular}{crr}
\hline
             & PSF HPD  & Radius \\
             & (arcsec) & (arcsec)           \\ \hline
Xtend        & 84  & 100                \\
Resolve      & 78       & FOV               \\
FPMA/FPMB    & 58       & 100                \\
XRT          & 18       & 100                \\
MOS1/MOS2/PN & 17       & 100                \\
ACIS         & 1      & 100                \\ \hline
\end{tabular}
\end{table}

%% file: PKS2155304/background_ratio.tex
\begin{table}[]
\centering
\caption{
Photon counts in the source ($C_{s}$) and background ($C_{b}$) spectral extraction regions for \pks.
Only imaging detectors are included in this table.
The quantities $S_{s}$ and $S_{b}$ denote the areas of the source and background extraction regions, respectively.
The quantity $\mathscr{R}$ represents the fraction of the source-region count surface density attributable to the source after background subtraction and is defined as
$\mathscr{R} = (C_{s}/S_{s} - C_{b}/S_{b})/(C_{s}/S_{s})$.
\label{tab:PKS2155304_background_ratio}
}
\begin{tabular}{ccrrrrc}
\hline
                       & Energy Band & $C_{s}$  & $C_{b}$  & $S_{s}$  & $S_{b}$  & $\mathscr{R}$ \\
                       & (keV)       & (Counts) & (Counts) & (arcmin$^{2}$) & (arcmin$^{2}$) &       \\ \hline
\multirow{2}{*}{Xtend} & 1$-$5         & 437241 & 845 & 7.94 & 14.13 & 0.999       \\
                       & 3$-$7         & 49657  & 550 & 7.94 & 14.13 & 0.994       \\ \hline
FPMA                   & 3$-$7         & 8408   & 104 & 1.4  & 4.91  & 0.996       \\ \hline
FPMB                   & 3$-$7         & 8383   & 172 & 1.4  & 4.91  & 0.994       \\ \hline
\multirow{2}{*}{XRT}   & 1$-$5         & 2704   & 3   & 1.93 & 1.93  & 0.999       \\
                       & 3$-$7         & 380    & 1   & 1.93 & 1.93  & 0.997       \\ \hline
\end{tabular}
\end{table}

%% file: G215_09/background_ratio.tex
\begin{table}[]
\centering
\caption{
Same as Table \ref{tab:PKS2155304_background_ratio} for \gtwo.
\label{tab:G215_09_background_ratio}
}
\begin{tabular}{ccrrrrc}
\hline
                       & Energy Band & $C_{s}$  & $C_{b}$  & $S_{s}$  & $S_{b}$  & $\mathscr{R}$ \\
                       & (keV)       & (Counts) & (Counts) & (arcmin$^{2}$) & (arcmin$^{2}$) &       \\ \hline
\multirow{2}{*}{Xtend} & 1$-$5         & 96897 & 1832 & 8.73 & 34.91 & 0.995       \\
                       & 3$-$7         & 65181 & 1162 & 8.73 & 34.91 & 0.996       \\ \hline
FPMA                   & 3$-$7         & 67234 & 6158 & 8.73 & 34.91 & 0.977       \\ \hline
FPMB                   & 3$-$7         & 62177 & 2889 & 8.73 & 34.91 & 0.988      \\ \hline
\multirow{2}{*}{XRT}   & 1$-$5         & 11026 & 248 & 8.73 & 34.91 & 0.994       \\
                       & 3$-$7         & 6188  & 82  & 8.73 & 34.91 & 0.997       \\ \hline
\multirow{2}{*}{MOS1}  & 1$-$5         & 24053 & 717 & 8.73 & 34.91 & 0.993       \\
                       & 3$-$7         & 13708 & 425 & 8.73 & 34.91 & 0.992      \\ \hline
\multirow{2}{*}{MOS2}  & 1$-$5         & 23745 & 705 & 8.73 & 34.91 & 0.993      \\
                       & 3$-$7         & 13653 & 405 & 8.73 & 34.91 & 0.993       \\ \hline
\multirow{2}{*}{PN}    & 1$-$5         & 44902 & 2591 & 8.73 & 34.91 & 0.986      \\
                       & 3$-$7         & 26220 & 1277 & 8.73 & 34.91 & 0.988      \\ \hline
\multirow{2}{*}{ACIS}  & 1$-$5         & 23151 & 604 & 8.73 & 10.45 & 0.978       \\
                       & 3$-$7         & 13210 & 397 & 8.73 & 10.45 & 0.975       \\ \hline
\end{tabular}
\end{table}

%% file: PKS2155304/intrinsic_broadband.tex
\begin{table}[]
\centering
\caption{
Best-fit parameters of broadband spectral analysis for the Xtend and Resolve spectra of \pks\ shown in Figure \ref{fig:PKS2155304_spectra_intrinsic}. $N_{\mathrm{H}}$ was fixed to the Galactic column density $1.42 \times 10^{20}$ cm$^{-2}$.  Note that the fluxes in the individual energy bands were calculated from the broadband best fit model and were not obtained from independent fits in each band.
\label{tab:PKS2155304_intrinsic_broadband}
}
\begin{spacing}{1.2}
\begin{tabular}{crrr}
\hline
Parameters (units) & Energy Band &  Xtend & Resolve \\ \hline
$\Gamma$ &           &      $2.76^{+0.01}_{-0.01}$ & $2.86^{+0.02}_{-0.02}$         \\
norm (10$^{-2}$)   &     &      $3.36^{+0.04}_{-0.04}$ & $4.00^{+0.14}_{-0.14}$         \\
Flux (10$^{-12}$ erg cm$^{-2}$ s$^{-1}$)   & 1.8$-$2.3 keV   &       $7.65^{+0.04}_{-0.05}$ & $8.53^{+0.17}_{-0.17}$         \\
                        & 2.3$-$4.0  keV &       $12.85^{+0.05}_{-0.05}$ & $13.81^{+0.17}_{-0.18}$         \\
                        & 4.0$-$6.0 keV  &       $6.52^{+0.04}_{-0.05}$ & $6.69^{+0.06}_{-0.07}$         \\
                        & 6.0$-$8.0  keV &       $3.54^{+0.04}_{-0.04}$ & $3.52^{+0.05}_{-0.05}$         \\
                        & 8.0$-$10.0  keV &      $2.26^{+0.03}_{-0.03}$ & $2.19^{+0.04}_{-0.04}$         \\
                        & 10.0$-$12.0 keV &      $1.58^{+0.02}_{-0.02}$ & $1.50^{+0.04}_{-0.04}$         \\ 
                        & 1.8$-$12.0 keV &      $34.39^{+0.17}_{-0.18}$ & $36.22^{+0.32}_{-0.37}$         \\ \hline
\multicolumn{2}{c}{$\chi^{2}$ (d.o.f)} &  $1265$ ($959$)     &    $1105$ ($1077$)    \\ \hline
\end{tabular}
\end{spacing}
\end{table}

%% file: PKS2155304/intrinsic_narrowband.tex
\begin{landscape}
\begin{table}[]
\centering
\caption{Best fit parameters of the narrow band spectral analysis for the Xtend and Resolve spectra of \pks.
$N_{\mathrm{H}}$ was fixed to the Galactic column density of $1.42 \times 10^{20}$ cm$^{-2}$.
The photon indices were fixed to the broadband best fit values of 2.76 and 2.86 for Xtend and Resolve, respectively. \label{tab:PKS2155_intrinsic_narrowband}}
\begin{spacing}{1.2}
\begin{tabular}{crrlrrl}
\hline
\multicolumn{1}{c}{} & \multicolumn{3}{c}{Xtend} & \multicolumn{3}{c}{Resolve} \\ \hline
\multicolumn{1}{c}{Energy Band}            & \multicolumn{1}{c}{norm} & \multicolumn{1}{c}{Flux} & \multicolumn{1}{c}{$\chi^{2}$ (d.o.f)} & \multicolumn{1}{c}{norm} & \multicolumn{1}{c}{Flux} & \multicolumn{1}{c}{$\chi^{2}$ (d.o.f)} \\
\multicolumn{1}{c}{(keV)}            & \multicolumn{1}{c}{(10$^{-2}$)}    & \multicolumn{1}{c}{(10$^{-12}$ erg cm$^{-2}$ s$^{-1}$)} &   & \multicolumn{1}{c}{(10$^{-2}$)}    & \multicolumn{1}{c}{(10$^{-12}$ erg cm$^{-2}$ s$^{-1}$)}  &  \\ \hline
1.8$-$2.3                              &      $3.25^{+0.02}_{-0.02}$ & $7.41^{+0.05}_{-0.05}$ & 128.41 (81) & $4.01^{+0.16}_{-0.16}$ & $8.54^{+0.34}_{-0.34}$ & 71.51 (53)              \\
2.3$-$4.0                              &      $3.50^{+0.02}_{-0.02}$ & $13.40^{+0.08}_{-0.10}$ & 318.58 (281) & $4.02^{+0.06}_{-0.06}$ & $13.87^{+0.19}_{-0.18}$ & 497.13 (437)              \\
4.0$-$6.0                              &      $3.38^{+0.04}_{-0.04}$ & $6.55^{+0.08}_{-0.08}$ & 301.55 (322) & $3.98^{+0.06}_{-0.06}$ & $6.65^{+0.10}_{-0.10}$ & 342.26 (363)              \\
6.0$-$8.0                              &      $3.22^{+0.06}_{-0.06}$ & $3.40^{+0.07}_{-0.07}$ & 167.87 (173) & $3.92^{+0.10}_{-0.09}$ & $3.45^{+0.08}_{-0.08}$ & 117.8 (149)              \\
8.0$-$10.0                              &     $2.89^{+0.11}_{-0.11}$ & $1.95^{+0.07}_{-0.07}$ & 56.61 (69) & $4.09^{+0.17}_{-0.17}$ & $2.24^{+0.09}_{-0.09}$ & 35.04 (51)              \\
10.0$-$12.0                             &     $2.94^{+0.23}_{-0.22}$ & $1.39^{+0.10}_{-0.11}$ & 27.33 (24) & $4.34^{+0.33}_{-0.31}$ & $1.63^{+0.12}_{-0.12}$ & 21.27 (15) \\ \hline
\end{tabular}
\end{spacing}
\end{table}
\end{landscape}

%% file: PKS2155304/cross.tex
\begin{landscape}
\begin{table}[]
\centering
\caption{
 Comparison of the best fit parameters of \pks\ between XRISM and each satellite obtained from the spectral analysis shown in Figure \ref{fig:PKS2155304_spectra}. $N_{\mathrm{H}}$ was fixed to the Galactic column density $1.42 \times 10^{20}$ cm$^{-2}$.\label{tab:PKS2155304_cross}
}
\begin{spacing}{1.2}
\begin{tabular}{cccrrrl}
\hline
                            &     Energy Band                     &  Instruments       & \multicolumn{1}{c}{$\Gamma$} & \multicolumn{1}{c}{norm} & \multicolumn{1}{c}{Flux} & $\chi^{2}$ (d.o.f) \\
                            &     (keV)                     &         & \multicolumn{1}{c}{}      & \multicolumn{1}{c}{($10^{-2}$)}     & \multicolumn{1}{c}{(10$^{-12}$ erg cm$^{-2}$ s$^{-1}$)} &      \\ \hline
\multirow{5}{*}{XRISM vs. NICER}  & \multirow{2}{*}{1$-$5 } & Xtend   &   $2.60^{+0.05}_{-0.05}$ & $3.27^{+0.09}_{-0.09}$ & $53.78^{+1.15}_{-1.06}$ & 184.55 (188)                         \\
                            &                          & XTI     &       $2.62^{+0.02}_{-0.02}$ & $3.25^{+0.04}_{-0.04}$ & $52.70^{+0.52}_{-0.50}$    & 308.99 (254)                      \\ \cline{2-7} 
                            & \multirow{3}{*}{3$-$7 } & Xtend   &       $3.20^{+0.27}_{-0.26}$ & $7.02^{+3.23}_{-2.15}$ & $15.88^{+0.79}_{-1.96}$    & 34.84 (29)                      \\
                            &                          & Resolve &     $2.98^{+0.33}_{-0.33}$ & $5.61^{+3.59}_{-2.2}$ & $17.68^{+1.02}_{-3.88}$ & 18.67 (13)                         \\
                            &                          & XTI     &    $2.81^{+0.17}_{-0.17}$ & $3.94^{+1.02}_{-0.8}$ & $15.97^{+0.48}_{-0.86}$ & 86.24 (78)                        \\ \hline
\multirow{5}{*}{XRISM vs. Swift}  & \multirow{2}{*}{1$-$5 } & Xtend   &   $2.55^{+0.03}_{-0.03}$ & $2.74^{+0.04}_{-0.04}$ & $46.46^{+0.55}_{-0.53}$ &   383.66 (332)                      \\
                            &                          & XRT     &  $2.09^{+0.08}_{-0.08}$ & $1.49^{+0.09}_{-0.08}$ & $35.53^{+1.29}_{-1.27}$ &   85.62 (75)                      \\ \cline{2-7} 
                            & \multirow{3}{*}{3$-$7 } & Xtend   &    $2.88^{+0.13}_{-0.13}$ & $4.01^{+0.84}_{-0.70}$ & $14.69^{+0.39}_{-0.62}$ &    97.25 (92)                    \\
                            &                          & Resolve &   $2.94^{+0.18}_{-0.18}$ & $4.56^{+1.45}_{-1.10}$ & $15.23^{+0.53}_{-1.06}$ &   47.63 (47)                      \\
                            &                          & XRT     &   $2.56^{+0.43}_{-0.42}$ & $2.35^{+1.99}_{-1.08}$ & $13.70^{+0.86}_{-3.91}$ & 4.53 (11)                       \\ \hline
\multirow{4}{*}{XRISM vs. NuSTAR} & \multirow{4}{*}{3$-$7 } & Xtend   &   $2.88^{+0.05}_{-0.05}$ & $3.98^{+0.31}_{-0.29}$ & $14.45^{+0.15}_{-0.19}$ &  393.7 (402)                       \\
                            &                          & Resolve &  $2.86^{+0.08}_{-0.08}$ & $3.86^{+0.47}_{-0.42}$ & $14.42^{+0.23}_{-0.31}$ &  294.5 (279)                      \\
                            &                          & FPMA    &     $2.80^{+0.08}_{-0.08}$ & $3.35^{+0.43}_{-0.38}$ & $13.77^{+0.24}_{-0.33}$ &  84.74 (97)                      \\
                            &                          & FPMB    &      $2.83^{+0.08}_{-0.08}$ & $3.75^{+0.49}_{-0.43}$ & $14.62^{+0.23}_{-0.35}$ &   95.54 (97)                      \\ \hline
\end{tabular}
\end{spacing}
\end{table}
\end{landscape}

%% file: G215_09/intrinsic_broadband.tex
\begin{table}[]
\centering
\caption{
Best-fit parameters of broadband spectral analysis for the Xtend and Resolve spectra of \gtwo\ shown in Figure \ref{fig:G215_09_spectra_intrinsic}. 
The fluxes have been corrected from the 200~arcsec radius used to normalize the ARFs to the 100~arcsec spectral extraction region using the corresponding XMM-Newton image count ratios. Note that the fluxes in the individual energy bands were calculated from the broadband best fit model and were not obtained from independent fits in each band.
\label{tab:G215_09_intrinsic_broadband}
}
\begin{spacing}{1.2}
\begin{tabular}{crrr}
\hline
Parameters (units) & Energy Band  & Xtend & Resolve \\ \hline
$N_{\mathrm{H}}$ ($10^{22}$ cm$^{-2}$) &  & $4.10^{+0.11}_{-0.11}$ & $3.46^{+0.34}_{-0.33}$ \\
$\Gamma$ & & $2.07^{+0.02}_{-0.02}$ & $2.07^{+0.04}_{-0.04}$ \\
norm (10$^{-2}$) &  & $3.21^{+0.13}_{-0.12}$ & $3.24^{+0.24}_{-0.22}$ \\
Flux (10$^{-12}$ erg cm$^{-2}$ s$^{-1}$) & 1.8$-$2.3 keV & $3.37^{+0.03}_{-0.04}$ & $4.05^{+0.22}_{-0.22}$ \\
 & 2.3$-$4.0 keV & $15.07^{+0.09}_{-0.10}$ & $16.22^{+0.20}_{-0.24}$ \\
 & 4.0$-$6.0 keV & $14.52^{+0.08}_{-0.09}$ & $14.93^{+0.12}_{-0.18}$ \\
 & 6.0$-$8.0 keV & $10.64^{+0.08}_{-0.09}$ & $10.84^{+0.10}_{-0.13}$ \\
 & 8.0$-$10.0 keV & $8.20^{+0.09}_{-0.10}$ & $8.34^{+0.11}_{-0.14}$ \\
 & 10.0$-$12.0 keV & $6.72^{+0.11}_{-0.12}$ & $6.81^{+0.13}_{-0.15}$ \\ 
  & 1.8$-$12.0 keV & $58.30^{+0.33}_{-0.37}$ & $60.97^{+0.52}_{-0.66}$ \\ \hline
\multicolumn{2}{c}{$\chi^{2}$ (d.o.f)} & $1315$ ($1234$) & $1515$ ($1488$) \\ \hline
\end{tabular}
\end{spacing}
\end{table}

%% file: G215_09/intrinsic_narrowband.tex
\begin{landscape}
\begin{table}[]
\centering
\caption{Best fit parameters of the narrow band spectral analysis for the Xtend and Resolve spectra of \gtwo.
$N_{\mathrm{H}}$ was fixed to the broadband best fit values of $4.10 \times 10^{22}$ cm$^{-2}$ and $3.46 \times 10^{22}$ cm$^{-2}$ for Xtend and Resolve, respectively.
The photon index was fixed to the broadband best fit value of 2.07 for both instruments. 
The fluxes have been corrected from the 200~arcsec radius used to normalize the ARFs to the 100~arcsec spectral extraction region using the corresponding XMM-Newton image count ratios.
\label{tab:G215_09_intrinsic_narrowband}}
\begin{spacing}{1.2}
\begin{tabular}{crrlrrl}
\hline
\multicolumn{1}{c}{} & \multicolumn{3}{c}{Xtend} & \multicolumn{3}{c}{Resolve} \\ \hline
\multicolumn{1}{c}{Energy Band}            & \multicolumn{1}{c}{norm} & \multicolumn{1}{c}{Flux} & \multicolumn{1}{c}{$\chi^{2}$ (d.o.f)} & \multicolumn{1}{c}{norm} & \multicolumn{1}{c}{Flux} & \multicolumn{1}{c}{$\chi^{2}$ (d.o.f)} \\
\multicolumn{1}{c}{(keV)}            & \multicolumn{1}{c}{(10$^{-2}$)}    & \multicolumn{1}{c}{(10$^{-12}$ erg cm$^{-2}$ s$^{-1}$)} &   & \multicolumn{1}{c}{(10$^{-2}$)}    & \multicolumn{1}{c}{(10$^{-12}$ erg cm$^{-2}$ s$^{-1}$)}  &  \\ \hline
1.8$-$2.3                              &     $3.19^{+0.04}_{-0.04}$ & $3.36^{+0.04}_{-0.04}$ & 124.92 (81) & $3.28^{+0.21}_{-0.20}$ & $4.1^{+0.26}_{-0.27}$ & 20.65 (20)               \\
2.3$-$4.0                              &     $3.21^{+0.03}_{-0.03}$ & $15.07^{+0.12}_{-0.12}$ & 297.76 (281) & $3.23^{+0.05}_{-0.05}$ & $16.19^{+0.24}_{-0.23}$ & 364.75 (391)               \\
4.0$-$6.0                              &     $3.22^{+0.03}_{-0.03}$ & $14.56^{+0.14}_{-0.14}$ & 352.63 (331) & $3.24^{+0.04}_{-0.04}$ & $14.95^{+0.19}_{-0.19}$ & 583.73 (556)               \\
6.0$-$8.0                              &     $3.22^{+0.04}_{-0.04}$ & $10.7^{+0.14}_{-0.15}$ & 294.61 (313) & $3.23^{+0.05}_{-0.05}$ & $10.81^{+0.18}_{-0.16}$ & 354.68 (327)              \\
8.0$-$10.0                              &    $3.13^{+0.07}_{-0.07}$ & $8.01^{+0.17}_{-0.16}$ & 182.91 (152) & $3.23^{+0.08}_{-0.08}$ & $8.31^{+0.21}_{-0.21}$ & 147.64 (135)              \\
10.0$-$12.0                             &    $3.22^{+0.12}_{-0.11}$ & $6.74^{+0.24}_{-0.26}$ & 50.01 (68) & $3.32^{+0.14}_{-0.14}$ & $6.98^{+0.31}_{-0.29}$ & 33.19 (48)            \\ \hline
\end{tabular}
\end{spacing}
\end{table}
\end{landscape}

%% file: G215_09/cross.tex
\begin{landscape}
\begin{table}[]
\centering
\caption{
 Comparison of the best fit parameters of \gtwo\ between XRISM and each satellite obtained from the spectral analysis shown in Figure \ref{fig:G215_09_spectra}. $N_{\mathrm{H}}$ was left free and fixed to the Galactic column density $1.23\times 10^{22}$ cm$^{-2}$ for 1$-$5 and 3$-$7 keV spectral analysis, respectively.
The Xtend and Resolve fluxes have been corrected from the 200~arcsec radius used to normalize the ARFs to the 100~arcsec spectral extraction region using the corresponding XMM-Newton image count ratios.
\label{tab:G215_09_cross}
}
\begin{spacing}{1.2}
\begin{tabular}{ccrrrrl}
\hline
Instruments            & Energy Band & \multicolumn{1}{c}{$N_{\mathrm{H}}$} & \multicolumn{1}{c}{$\Gamma$} & \multicolumn{1}{c}{norm} & \multicolumn{1}{c}{Flux} & \multicolumn{1}{c}{$\chi^{2}$ (d.o.f)}\\
                       & (keV)       & \multicolumn{1}{c}{ ($10^{22}$ cm$^{-2}$)} &       & \multicolumn{1}{c}{($10^{-2}$)}     & \multicolumn{1}{c}{(10$^{-12}$ erg cm$^{-2}$ s$^{-1}$)}   & \\ \hline
\multirow{2}{*}{Xtend} & 1$-$5          & $3.09^{+0.05}_{-0.05}$ & $1.75^{+0.03}_{-0.03}$ & $2.01^{+0.09}_{-0.08}$ & $28.24^{+0.16}_{-0.18}$ & 780.10 (656)\\ 
                       & 3$-$7          &    1.23  (Fixed) & $1.76^{+0.03}_{-0.03}$ & $1.76^{+0.07}_{-0.07}$ & $29.23^{+0.18}_{-0.20}$ & 726.12 (664) \\ \hline
Resolve                & 3$-$7          &    1.23  (Fixed) & $1.83^{+0.04}_{-0.04}$ & $2.01^{+0.13}_{-0.12}$ & $30.25^{+0.26}_{-0.28}$ & 1074.59 (1039) \\ \hline
FPMA                   & 3$-$7          &    1.23  (Fixed) & $1.75^{+0.03}_{-0.03}$ & $1.42^{+0.07}_{-0.06}$ & $26.89^{+0.17}_{-0.19}$ & 118.35 (97) \\ \hline
FPMB                   & 3$-$7          &    1.23  (Fixed) & $1.87^{+0.03}_{-0.03}$ & $1.81^{+0.09}_{-0.08}$ & $28.72^{+0.20}_{-0.21}$ & 116.36 (97) \\ \hline
\multirow{2}{*}{XRT}   & 1$-$5          &    $3.38^{+0.19}_{-0.19}$ & $1.88^{+0.10}_{-0.10}$ & $1.98^{+0.30}_{-0.26}$ & $26.85^{+0.39}_{-0.62}$ & 215.34 (258) \\
                       & 3$-$7          &    1.23  (Fixed) & $1.74^{+0.10}_{-0.10}$ & $1.44^{+0.22}_{-0.19}$ & $27.90^{+0.57}_{-0.76}$ & 124.65 (153) \\ \hline
\multirow{2}{*}{MOS1}  & 1$-$5          &    $2.61^{+0.10}_{-0.10}$ & $1.64^{+0.06}_{-0.06}$ & $1.24^{+0.11}_{-0.10}$ & $24.58^{+0.26}_{-0.33}$ & 486.15 (543) \\
                       & 3$-$7          &    1.23  (Fixed) & $1.67^{+0.06}_{-0.06}$ & $1.19^{+0.12}_{-0.11}$ & $25.59^{+0.36}_{-0.44}$ & 337.11 (332) \\ \hline
\multirow{2}{*}{MOS2}  & 1$-$5          &    $2.79^{+0.11}_{-0.11}$ & $1.68^{+0.06}_{-0.06}$ & $1.35^{+0.12}_{-0.11}$ & $24.91^{+0.26}_{-0.31}$ & 588.11 (548) \\
                       & 3$-$7          &    1.23  (Fixed) & $1.85^{+0.06}_{-0.06}$ & $1.56^{+0.15}_{-0.14}$ & $25.43^{+0.35}_{-0.44}$ & 371.64 (336) \\ \hline
\multirow{2}{*}{PN}    & 1$-$5          &    $2.70^{+0.08}_{-0.08}$ & $1.68^{+0.05}_{-0.05}$ & $1.42^{+0.09}_{-0.08}$ & $26.83^{+0.22}_{-0.25}$ & 711.75 (759) \\
                       & 3$-$7          &    1.23  (Fixed) & $1.72^{+0.04}_{-0.04}$ & $1.39^{+0.09}_{-0.09}$ & $27.77^{+0.27}_{-0.33}$ & 558.28 (589) \\ \hline
\multirow{2}{*}{ACIS}  & 1$-$5          &    $3.16^{+0.15}_{-0.14}$ & $1.83^{+0.08}_{-0.07}$ & $2.02^{+0.22}_{-0.20}$ & $30.04^{+0.31}_{-0.42}$ & 280.57 (259) \\
                       & 3$-$7          &    1.23  (Fixed) & $1.81^{+0.07}_{-0.07}$ & $1.77^{+0.19}_{-0.17}$ & $30.58^{+0.46}_{-0.57}$ & 187.85 (204) \\ \hline
\end{tabular}
\end{spacing}
\end{table}
\end{landscape}

%% file: PKS2155304/ratio.tex
\begin{table}[]
\centering
\caption{XRISM intrinsic flux ratio for \pks\ shown in Figure \ref{fig:PKS2155304_intrinsic_calibration}. The left and center columns show the flux ratio of the narrow band fitting results to the values calculated from the broadband best fit model for Xtend and Resolve, respectively.
The right column shows the flux ratio of Xtend to Resolve obtained from the narrow band fitting.
\label{tab:PKS2155_304_ratio}
}
\begin{spacing}{1.2}
\begin{tabular}{crrr}
\hline
\multicolumn{1}{c}{} & \multicolumn{1}{c}{Xtend}          & \multicolumn{1}{c}{Resolve}        & \multicolumn{1}{c}{Xtend vs. Resolve} \\ \hline
\multicolumn{1}{c}{Energy Band} & \multicolumn{1}{c}{Flux Ratio}     & \multicolumn{1}{c}{Flux Ratio}     & \multicolumn{1}{c}{Flux Ratio}        \\
\multicolumn{1}{c}{(keV)} & \multicolumn{1}{c}{(Narrow / Broad)} & \multicolumn{1}{c}{(Narrow / Broad)} & \multicolumn{1}{c}{(Xtend / Resolve)}   \\ \hline
1.8$-$2.3                 & $0.97^{+0.01}_{-0.01}$ & $1.00^{+0.04}_{-0.04}$ & $0.87^{+0.04}_{-0.04}$                                       \\
2.3$-$4.0                 & $1.04^{+0.01}_{-0.01}$ & $1.01^{+0.02}_{-0.02}$ & $0.96^{+0.01}_{-0.01}$                                       \\
4.0$-$6.0                 & $1.01^{+0.01}_{-0.01}$ & $1.00^{+0.02}_{-0.02}$ & $0.98^{+0.02}_{-0.02}$                                       \\
6.0$-$8.0                 & $0.96^{+0.02}_{-0.02}$ & $0.98^{+0.03}_{-0.03}$ & $0.98^{+0.03}_{-0.03}$                                       \\
8.0$-$10.0                & $0.86^{+0.03}_{-0.03}$ & $1.02^{+0.05}_{-0.05}$ & $0.87^{+0.05}_{-0.05}$                                       \\
10.0$-$12.0               & $0.88^{+0.07}_{-0.07}$ & $1.08^{+0.08}_{-0.08}$ & $0.85^{+0.09}_{-0.09}$                                       \\ \hline
\end{tabular}
\end{spacing}
\end{table}

%% file: G215_09/ratio.tex
\begin{table}[]
\centering
\caption{Same as Table \ref{tab:PKS2155_304_ratio} for \gtwo \label{tab:G215_09_ratio}.}
\begin{spacing}{1.2}
\begin{tabular}{crrr}
\hline
\multicolumn{1}{c}{} & \multicolumn{1}{c}{Xtend}          & \multicolumn{1}{c}{Resolve}        & \multicolumn{1}{c}{Xtend vs. Resolve} \\ \hline
\multicolumn{1}{c}{Energy Band} & \multicolumn{1}{c}{Flux Ratio}     & \multicolumn{1}{c}{Flux Ratio}     & \multicolumn{1}{c}{Flux Ratio}        \\
\multicolumn{1}{c}{(keV)} & \multicolumn{1}{c}{(Narrow / Broad)} & \multicolumn{1}{c}{(Narrow / Broad)} & \multicolumn{1}{c}{(Xtend / Resolve)}   \\ \hline
1.8$-$2.3                 &   $1.00^{+0.02}_{-0.02}$ & $1.01^{+0.09}_{-0.09}$ & $0.82^{+0.05}_{-0.05}$                                     \\
2.3$-$4.0                 &   $1.00^{+0.01}_{-0.01}$ & $1.00^{+0.02}_{-0.02}$ & $0.93^{+0.02}_{-0.02}$                                     \\
4.0$-$6.0                 &   $1.00^{+0.01}_{-0.01}$ & $1.00^{+0.02}_{-0.02}$ & $0.97^{+0.02}_{-0.02}$                                     \\
6.0$-$8.0                 &   $1.01^{+0.02}_{-0.02}$ & $1.00^{+0.02}_{-0.02}$ & $0.99^{+0.02}_{-0.02}$                                     \\
8.0$-$10.0                &   $0.98^{+0.02}_{-0.02}$ & $1.00^{+0.03}_{-0.03}$ & $0.97^{+0.03}_{-0.03}$                                     \\
10.0$-$12.0               &   $1.00^{+0.04}_{-0.04}$ & $1.03^{+0.05}_{-0.05}$ & $0.96^{+0.06}_{-0.06}$                                     \\ \hline
\end{tabular}
\end{spacing}
\end{table}

%% file: PKS2155304/cross_ratio.tex
\begin{table}[]
\centering
\caption{
Flux ratio between XRISM and other satellites for \pks\ shown in Figure \ref{fig:PKS2155304_flux_gamma_contour}. The ``Overlap'' column indicates whether the 99\% confidence contours in the flux--$\Gamma$ plane overlap. \label{tab:PKS2155304_cross_ratio}
}
\begin{spacing}{1.2}
\begin{tabular}{cccccc} 
\hline
                           &             & \multicolumn{2}{c}{Xtend}                                & \multicolumn{2}{c}{Resolve}                                \\ \hline
Instruments                             & Energy Band & \multicolumn{1}{c}{Flux Ratio}      & Overlap & \multicolumn{1}{c}{Flux Ratio}        & Overlap \\
                            & (keV)       & \multicolumn{1}{c}{(Xtend / Other)} &                          & \multicolumn{1}{c}{(Resolve / Other)} &                          \\ \hline
\multirow{2}{*}{XTI}  & 1$-$5 & $1.02$ & Y & $-$ & $-$ \\
                      & 3$-$7 & $0.99$ & Y & $1.11$ & Y \\ \hline
\multirow{2}{*}{XRT}  & 1$-$5 & $1.31$ & N & $-$ & $-$ \\
                      & 3$-$7 & $1.07$ & Y & $1.11$ & Y \\ \hline
FPMA                  & 3$-$7 & $1.05$ & Y & $1.05$ & Y \\ \hline
FPMB                  & 3$-$7 & $0.99$ & Y & $0.99$ & Y \\ \hline
\end{tabular}
\end{spacing}
\end{table}

%% file: G215_09/cross_ratio.tex
\begin{table}[]
\centering
\caption{
Flux ratio between XRISM and other satellites for \gtwo\ shown in Figure \ref{fig:G215_09_flux_gamma_contour}. The ``Overlap'' column indicates whether the 99\% confidence contours in the flux--$\Gamma$ plane overlap. \label{tab:G215_09_cross_ratio}
}
\begin{spacing}{1.2}
\begin{tabular}{cccccc}
\hline
                            &             & \multicolumn{2}{c}{Xtend}                                & \multicolumn{2}{c}{Resolve}                                \\ \hline
Instruments                             & Energy Band & \multicolumn{1}{c}{Flux Ratio}      & Overlap & \multicolumn{1}{c}{Flux Ratio}        & Overlap \\
                            & (keV)       & \multicolumn{1}{c}{(Xtend / Other)} &                          & \multicolumn{1}{c}{(Resolve / Other)} &                          \\ \hline

\multirow{2}{*}{XRT}  & 1$-$5 & 1.05 & N & $-$ & $-$ \\
                      & 3$-$7 & 1.05 & Y & 1.08 & N \\ \hline
\multirow{2}{*}{MOS1} & 1$-$5 & 1.15 & N & $-$ & $-$ \\
                      & 3$-$7 & 1.14 & N & 1.18 & N \\ \hline
\multirow{2}{*}{MOS2}  & 1$-$5 & 1.13 & N  & $-$ & $-$ \\
                      & 3$-$7 & 1.15 & N & 1.19 & N \\ \hline
\multirow{2}{*}{PN}  & 1$-$5 & 1.05 & N & $-$ & $-$ \\
                      & 3$-$7 & 1.05 & N & 1.09 & N \\ \hline
\multirow{2}{*}{ACIS}  & 1$-$5 & 0.94 & N & $-$ & $-$ \\
                      & 3$-$7 & 0.96 & N & 0.99 & Y \\ \hline
FPMA                  & 3$-$7 & 1.09 & N & 1.12 & N \\ \hline
FPMB                  & 3$-$7 & 1.02 & N & 1.05 & N \\ \hline
\end{tabular}
\end{spacing}
\end{table}